\documentclass[10pt,twocolumn,letterpaper]{article}
\usepackage[pagenumbers]{cvpr}

\usepackage{bm}
\usepackage{cuted}
\usepackage{caption}
\usepackage{makecell}
\usepackage{amssymb}
\usepackage{float}    
\usepackage{caption}  
\usepackage{array}  
\usepackage{booktabs}
\usepackage{siunitx}
\usepackage{multirow}
\usepackage[ruled,linesnumbered]{algorithm2e}
\usepackage[table]{xcolor} 
\SetAlgoCaptionSeparator{.}
\DontPrintSemicolon
\SetKwInOut{Input}{Input}
\SetKwInOut{Output}{Output}
\SetKw{Return}{return}

\newcommand{\cmark}{\ensuremath{\checkmark}}
\newcommand{\xmark}{\ensuremath{\times}}
\renewcommand{\thealgocf}{S\arabic{algocf}}

\newcolumntype{B}{S[table-format=1.4]}
\newcolumntype{P}{S[table-format=2.2]}
\newcolumntype{M}{S[table-format=1.4]}
\newcolumntype{L}{S[table-format=1.4]}
\newcolumntype{D}{S[table-format=1.4]}
\newcolumntype{T}{S[table-format=2.2]}

\definecolor{cvprblue}{rgb}{0.21,0.49,0.74}
\usepackage[pagebackref,breaklinks,colorlinks,allcolors=cvprblue]{hyperref}

\title{Foresight-DDCM: Future Trajectory Guidance for Zero-Shot Diffusion-Based Image Compression}

\author{
    \begin{tabular}{c}
    Xiangxu Wu$^{1}$ \quad Haidi Huang$^{2}$ \quad Hao Wang$^{1}$ \quad
    Jiarun Song$^{1}$ \quad Fuzheng Yang$^{1}$ \\[0.6em]
    {\small $^{1}$School of Telecommunications Engineering, Xidian University,
     Xi'an 710071, China} \\
    {\small $^{2}$School of Electronics and Information, Northwestern Polytechnical University, Xi'an 710072, China} \\[0.4em]
    {\tt\small 25011210893@stu.xidian.edu.cn \quad huanghaidi@mail.nwpu.edu.cn} \\ {\tt\small 18010190023@stu.xidian.edu.cn \quad jrsong@xidian.edu.cn \quad fzhyang@mail.xidian.edu.cn}
  \end{tabular}
}

\hypersetup{
  pdftitle={\thetitle},
  pdfauthor={Xiangxu Wu, Haidi Huang, Hao Wang, Jiarun Song, Fuzheng Yang}
}

\begin{document}
\maketitle

\begin{strip}
    \vspace{-36pt}
    \centering
    \includegraphics[width=\textwidth]{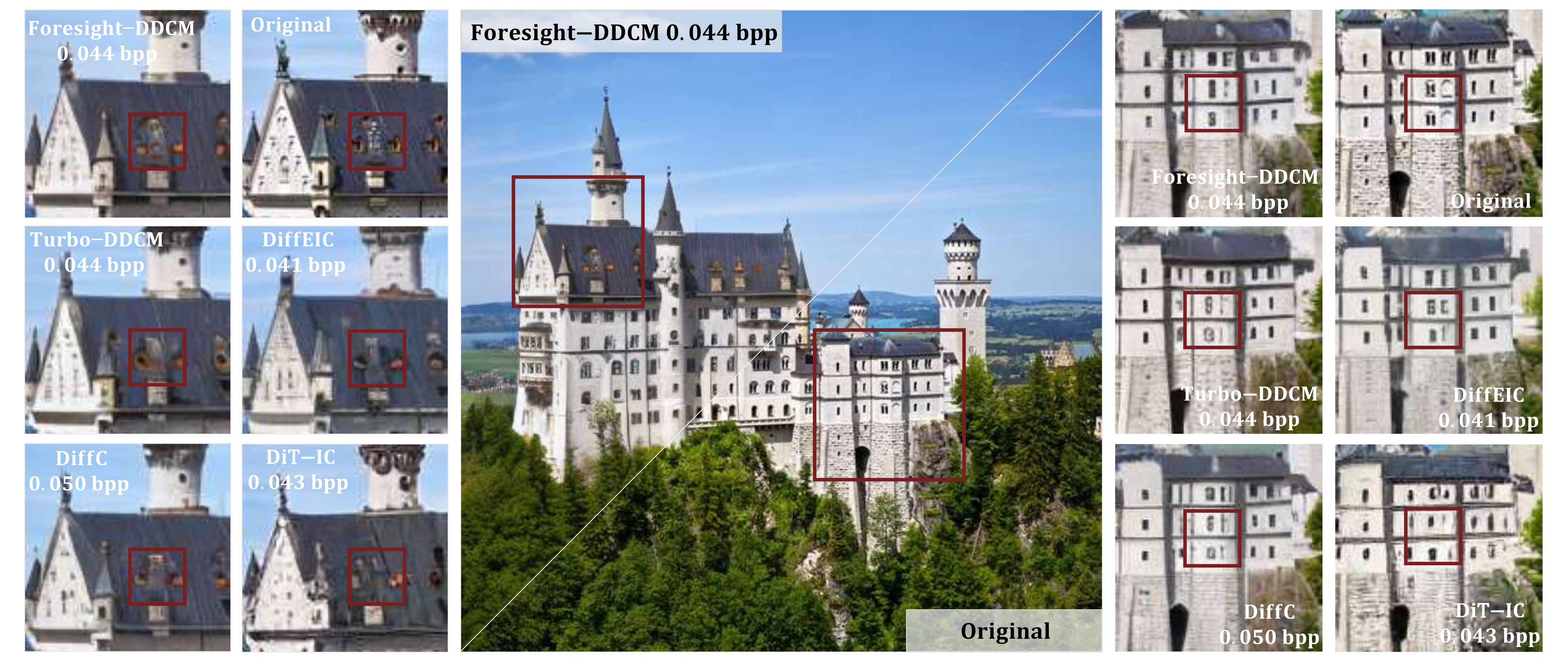}
    \captionsetup{hypcap=false}
    \captionof{figure}{\textbf{Visual comparison at low bitrates.} The proposed Foresight-DDCM better preserves roof openings and window details. In contrast, reconstructions from Turbo-DDCM~\cite{vaisman2026turbo}, DiffC~\cite{vonderfecht2025lossy}, DiffEIC~\cite{li2024diffeic}, and DiT-IC~\cite{shi2026ditic} show visible distortions in local details within the highlighted regions.}
    \label{fig:intro}
\end{strip}

\begin{abstract}
Zero-shot diffusion-based image compression has made substantial progress in recent years. Existing zero-shot methods compress an image by selecting diffusion noise vectors (atoms) from discrete codebooks to guide the denoiser in reconstructing the target image. However, their atom selection criteria do not account for how the selected atoms affect subsequent denoising, causing a loss of fine details in reconstructed images at low bitrates.
To address this, we introduce Foresight-DDCM, a trajectory-aware method that uses future denoising information to guide codebook atom selection for zero-shot diffusion-based image compression. First, future-step lookahead (FSL) evaluates how codebook atom selection affects subsequent denoising. Then, future-to-current gradient transfer (FCGT) converts this lookahead information into atom replacement scores for discrete atom selection. Furthermore, to extend lookahead guidance to image reconstruction, RGB reconstruction feedback (RGB-FB) uses the reconstruction error of the decoded clean-latent prediction to guide atom selection in the final denoising steps.
Experiments on Kodak24, DIV2K, and CLIC 2020 show that Foresight-DDCM achieves average BD-rate reductions of $31.4\%$ for PSNR and $15.9\%$ for MS-SSIM relative to the latest zero-shot method Turbo-DDCM and remains competitive in terms of LPIPS and DISTS. Our code will be released upon acceptance.
\end{abstract}    
\section{Introduction}
\label{sec:intro}

In recent years, image compression has shifted toward neural methods~\cite{balle2017end,toderici2017full,li2020neural,balle2018variational,minnen2018joint,he2022elic}. More recently, diffusion models~\cite{sohl2015deep,ho2020ddpm,song2021score,nichol2021improved,karras2022elucidating,peebles2023scalable} have been applied to this task. In particular, diffusion-based compression methods generally fall into three categories: training models from scratch specifically for
compression~\cite{ghouse2023residual,yang2023conditional}, fine-tuning pretrained models for compression~\cite{careil2024perco}, or directly reusing pretrained models in a zero-shot setting~\cite{theis2022lossy,elata2024zero,ohayon2025ddcm,vonderfecht2025lossy}. Among these approaches, zero-shot methods enable the same pretrained diffusion backbone to be shared across tasks such as image compression, restoration, and generation, thereby facilitating model reuse and deployment.

\begin{figure}[t]
    \centering
    \includegraphics[width=0.86\linewidth]{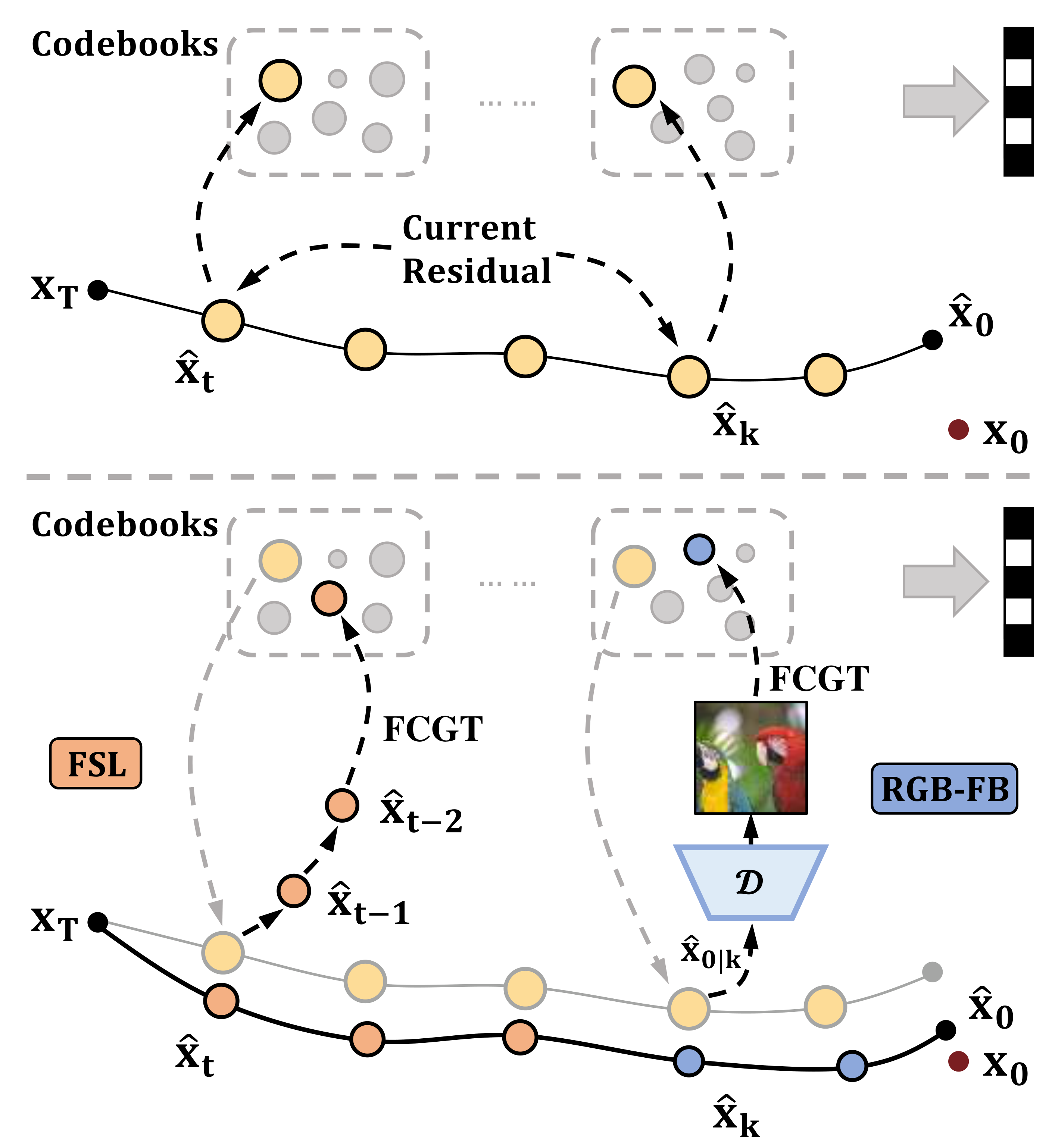}
    \caption{\textbf{(Top) Residual-based codebook selection.} Atoms are selected according to their absolute inner products with the current latent-space residual. \textbf{(Bottom) Trajectory-aware codebook selection in Foresight-DDCM.} Starting from a residual-based atom combination, FSL evaluates its effect on subsequent denoising, and FCGT converts the lookahead gradients into scores for atom replacement. RGB-FB further decodes the clean-latent prediction using the VAE decoder $\mathcal{D}$ and backpropagates its reconstruction error relative to the original image to guide atom selection in the final denoising steps.
}
    \label{fig:residual}
    \vspace{-8pt}
\end{figure}

Among existing zero-shot methods, DDCM~\cite{ohayon2025ddcm} selects noise vectors (atoms) from reproducible Gaussian codebooks and transmits their indices. In latent-space compression, it selects atoms according to their correlation with the residual between the target latent and the predicted clean latent (Fig.~\ref{fig:residual}, Top). For multi-atom selection, it employs matching pursuit (MP)~\cite{mallat1993matching} to greedily combine atoms that best match this residual. Building on DDCM, Turbo-DDCM~\cite{vaisman2026turbo} further accelerates multi-atom selection by exploiting the near-orthogonality of Gaussian atoms in high-dimensional spaces. It directly selects the $M$ atoms with the largest absolute inner products with this residual, enabling computationally efficient encoding at low bitrates.

However, codebook selection in DDCM~\cite{ohayon2025ddcm} and Turbo-DDCM~\cite{vaisman2026turbo} relies solely on the current denoising residual, without accounting for how the selected atom combination affects the subsequent denoising trajectory. This raises a central question: \textit{How can future trajectory information be efficiently incorporated into codebook selection at the current timestep?}

To address this question, we propose Foresight-DDCM, which incorporates future denoising trajectory information into current codebook selection for zero-shot diffusion-based image compression (Fig.~\ref{fig:residual}, Bottom). 
First, our future-step lookahead (FSL) evaluates atom combinations by considering both the prediction error at the next denoising step and the current residual approximation error propagated through subsequent denoising steps. 
Then, future-to-current gradient transfer (FCGT) translates this evaluation into scores for discrete atom replacement. Inspired by vector--Jacobian product (VJP)~\cite{baydin2018automatic}, FCGT backpropagates the gradient of the FSL loss to the current noise combination. This allows codebook atoms to be ranked without a separate future denoising evaluation for each atom.
Furthermore, to extend lookahead guidance to image reconstruction, RGB reconstruction feedback (RGB-FB) decodes the predicted clean latent to estimate the reconstructed image. It backpropagates the RGB reconstruction loss through the variational autoencoder (VAE) decoder~\cite{rombach2022highresolution} to guide atom selection in the final denoising steps.

Benefiting from these designs, Foresight-DDCM enables to produce high-fidelity reconstructions even at low bitrates. Extensive experiments on Kodak24~\cite{franzen1999kodak}, DIV2K~\cite{agustsson2017ntire}, and CLIC 2020~\cite{toderici2020clic} show that Foresight-DDCM achieves average BD-rate reductions of $31.4\%$ for PSNR and $15.9\%$ for MS-SSIM~\cite{wang2003multiscale} relative to Turbo-DDCM while maintaining the same decoding complexity. Further experiments applying the proposed guidance strategies to DiffC demonstrate their applicability across zero-shot compression frameworks.

We summarize our contributions as follows:
\begin{itemize}
    \item We propose Foresight-DDCM, which incorporates future denoising information into current codebook selection for zero-shot diffusion-based image compression.

    \item We develop FSL to evaluate current atom combinations by accounting for their effects on the subsequent denoising trajectory. Then, we use FCGT to backpropagate the gradient of the FSL loss to the current noise combination and convert it into scores for discrete atom replacement.

    \item To extend lookahead guidance to image reconstruction, we introduce RGB-FB to further account for reconstruction quality. It  decodes the predicted clean latent and uses the RGB reconstruction loss to guide atom selection in the final denoising steps.

    \item Experiments demonstrate that Foresight-DDCM achieves high reconstruction fidelity and competitive perceptual quality at low bitrates. Applying the proposed guidance strategies to DiffC further improves reconstruction fidelity, supporting their applicability across zero-shot compression frameworks.
\end{itemize}
\section{Related Work}
\label{sec:related}

\subsection{Training-Based Diffusion Image Compression}
\label{sec:related_training}

Methods that require training either learn dedicated diffusion models from scratch or fine-tune pretrained models. DIRAC~\cite{ghouse2023residual} learns residual diffusion to enhance reconstruction quality, while Yang and Mandt~\cite{yang2023conditional} train a conditional diffusion decoder. PerCo~\cite{careil2024perco}, PerCo (SD)~\cite{korber2024perco}, and DiffEIC~\cite{li2024diffeic} adapt pretrained diffusion priors to compressed representations. More recently, StableCodec~\cite{zhang2025stablecodec}, Park et al.~\cite{park2026single}, and OneDC~\cite{xue2025onedc} adopt one-step diffusion to reduce iterative denoising costs. These approaches still require compression-specific training or fine-tuning, whereas zero-shot methods allow the same pretrained backbone to be reused across tasks, thereby simplifying deployment across diverse environments.

\subsection{Zero-Shot Diffusion-Based Image Compression}
\label{sec:related_zero_shot}

Zero-shot methods guide pretrained diffusion models using
the information conveyed by the bitstream.
IPIC~\cite{xu2024ipic} combines a pretrained compressor with
generative inversion under an idempotence constraint.
DiffC~\cite{theis2022lossy,theis2022communication} uses reverse
channel coding, and Vonderfecht and Liu~\cite{vonderfecht2025lossy}
extend it to modern diffusion models with an optimized implementation.
PSC~\cite{elata2024zero} constructs image-adaptive transforms
through posterior sampling.
These approaches introduce inversion, random-variable coding,
or repeated posterior sampling into compression.
Some methods use codebooks to formulate compression as noise selection
and encode the selected atom indices.
DDCM~\cite{ohayon2025ddcm} uses reproducible Gaussian codebooks,
Turbo-DDCM~\cite{vaisman2026turbo} accelerates multi-atom selection,
and H-DDCM~\cite{ronai2026hddcm} reduces computation and memory
through implicit Hadamard codebooks.
Their selection criteria remain based on the current residual.
The closely related method TC-DDCM~\cite{zhang2026tcddcm} incorporates trajectory information
by matching a precomputed inversion trajectory.
Our method instead evaluates the subsequent denoising response
induced by the current atom combination to guide its selection.

\subsection{Lookahead Guidance in Diffusion Generation}
\label{sec:related_lookahead}

Future generation outcomes have also been used to guide sampling.
D-Flow~\cite{benhamu2024dflow} optimizes the initial noise by
backpropagating an output loss through the sampling process.
LiDAR~\cite{kim2026lidar} estimates future rewards using
few-step lookahead samples.
Motivated by these ideas, we use future denoising information to efficiently select atom combinations from discrete codebooks under a fixed bitrate constraint.

To introduce the formulation underlying our method, we review the reverse diffusion process and the codebook selection mechanisms of DDCM and Turbo-DDCM in the following section.
\section{Preliminary and Motivation}
\label{sec:preliminary}

\paragraph{Denoising Diffusion Probabilistic Models.}
DDPM~\cite{ho2020ddpm} generates clean latents by iteratively
denoising Gaussian noise through the reverse transition
\begin{equation}
    \bm{x}_{t-1}
    =
    \bm{\mu}_t(\bm{x}_t)+\sigma_t\bm{z}_t,
    \qquad
    \bm{z}_t\sim\mathcal{N}(\bm{0},\bm{I}),
\label{eq:prelim_reverse}
\end{equation}
where $\bm{\mu}_t(\bm{x}_t)$ and $\sigma_t$ denote the mean
and standard deviation, respectively.
The posterior variance is given by
\begin{equation}
    \sigma_t^2
    =
    \frac{(1-\alpha_t)(1-\bar{\alpha}_{t-1})}
         {1-\bar{\alpha}_t},
\label{eq:prelim_variance}
\end{equation}
where $\alpha_t\in(0,1)$ is the forward noise schedule coefficient,
$\bar{\alpha}_t=\prod_{s=1}^{t}\alpha_s$, and $\bar{\alpha}_0=1$.
Given the clean-latent prediction
$\widehat{\bm{x}}_{0|t}=f_\theta(\bm{x}_t,t)$,
the reverse mean is
\begin{equation}
\begin{gathered}
    \bm{\mu}_t(\bm{x}_t)
    =
    A_t\widehat{\bm{x}}_{0|t}+B_t\bm{x}_t,
    \\
    A_t
    =
    \frac{\sqrt{\bar{\alpha}_{t-1}}(1-\alpha_t)}
         {1-\bar{\alpha}_t},
    \qquad
    B_t
    =
    \frac{\sqrt{\alpha_t}(1-\bar{\alpha}_{t-1})}
         {1-\bar{\alpha}_t}.
\end{gathered}
\label{eq:prelim_ab}
\end{equation}

\paragraph{Denoising Diffusion Codebook Models.}
DDCM~\cite{ohayon2025ddcm} adapts the DDPM reverse process
for image compression by replacing the Gaussian noise
in Eq.~\eqref{eq:prelim_reverse} with noise atoms selected
from reproducible codebooks
\[
    \bm{C}_t
    =
    [\bm{c}_t^{(1)},\ldots,\bm{c}_t^{(K)}],
    \qquad t=T,\ldots,2,
\]
where the $K$ atoms $\bm{c}_t^{(k)}$ are independently sampled from $\mathcal{N}(\bm{0},\bm{I})$.
The reverse update becomes
\begin{equation}
    \bm{x}_{t-1}
    =
    \bm{\mu}_t(\bm{x}_t)
    +\sigma_t\bm{c}_t^{(k_t)}.
\label{eq:prelim_ddcm}
\end{equation}
For compression, the encoder selects the atom with the largest
inner product with the residual between the target latent
$\bm{x}_0$ and the predicted clean latent:
\begin{equation}
\begin{gathered}
    k_t
    =
    \mathop{\arg\max}_{k\in\{1,\ldots,K\}}
    \left\langle\bm{c}_t^{(k)},\bm{r}_t\right\rangle,
    \\
    \bm{r}_t=\bm{x}_0-\widehat{\bm{x}}_{0|t}.
\end{gathered}
\label{eq:k_t}
\end{equation}
During decompression, the decoder uses the transmitted indices to select the same atoms from the shared codebooks.

\begin{figure*}[!t]
    \centering
    \includegraphics[width=0.96\textwidth]{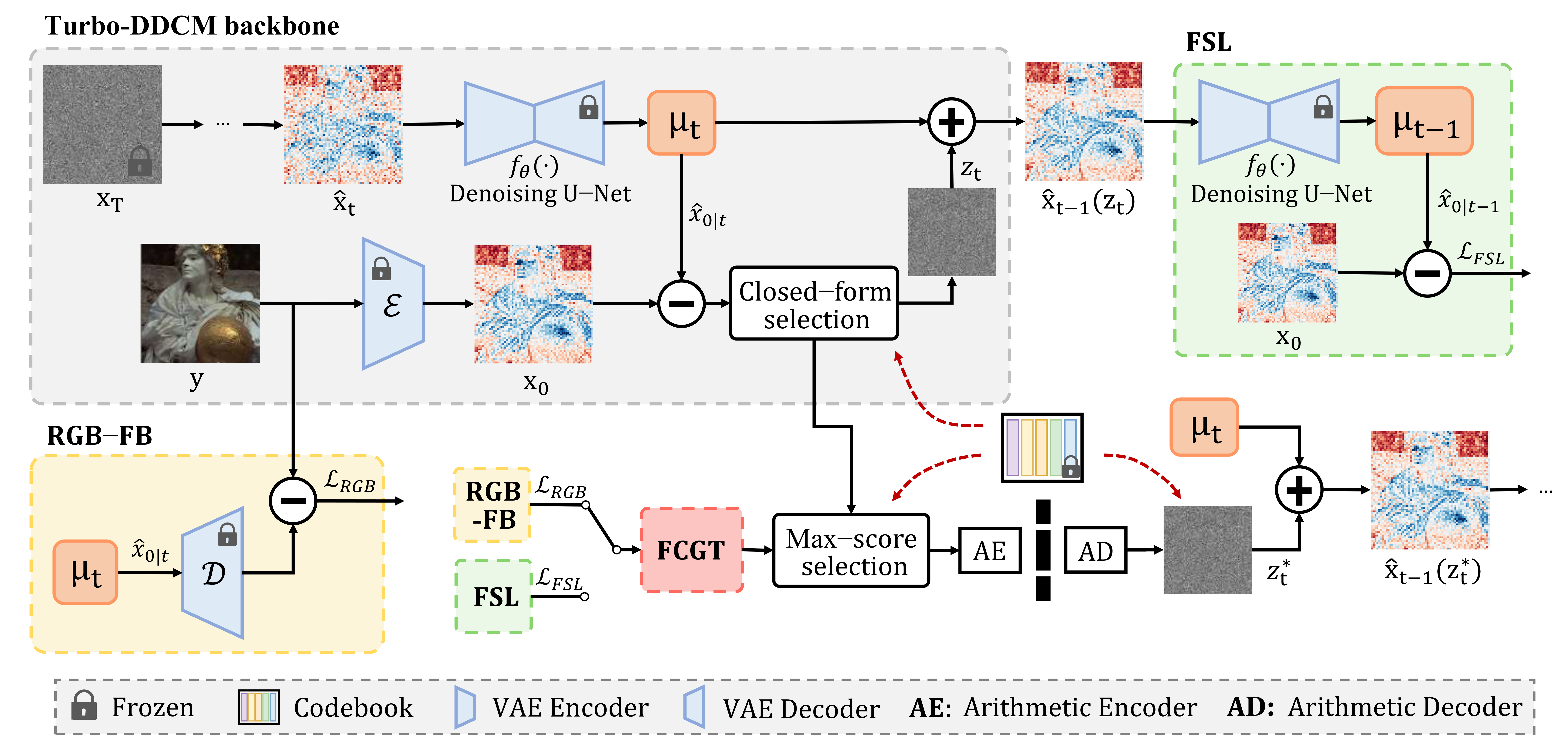}
    \caption{
    \textbf{Overview of Foresight-DDCM.}
    First, the Turbo-DDCM backbone provides an initial top-$M$
    atom combination and the corresponding updated latent
    for lookahead evaluation.
    Then, FSL performs one additional denoiser evaluation
    to compute $\mathcal{L}_{\mathrm{FSL}}$, which accounts
    for the prediction error at the next timestep and the
    propagated current residual-fitting error.
    FCGT then converts the FSL loss gradient into atom
    replacement scores to update the combination.
    To extend this guidance to image reconstruction, RGB-FB
    uses the VAE decoder $\mathcal{D}$ to decode the current
    clean-latent prediction and computes $\mathcal{L}_{\mathrm{RGB}}$
    against the original RGB image $\bm{y}$.
    Its negative gradient is combined with the current residual to guide atom selection in the final denoising steps.
    The decoder uses the transmitted atom indices and coefficients to reconstruct the noise combination
    and perform reverse diffusion.
}
    \label{fig:lookahead_overview}
    \vspace{-5pt}
\end{figure*}

\paragraph{Turbo-DDCM.}
Turbo-DDCM~\cite{vaisman2026turbo} extends DDCM by introducing an efficient strategy for approximating the current residual with a sparse combination of $M$ atoms.
For one-bit coefficients, atom selection is formulated as
\begin{equation}
\begin{aligned}
    \bm{s}_t^{*}
    &=
    \mathop{\arg\min}_{\bm{s}_t\in\mathbb{R}^{K}}
    \left\|\bm{C}_t\bm{s}_t-\bm{r}_t\right\|_2^2,
    \\
    \text{s.t.}\quad
    \|\bm{s}_t\|_0&=M,
    \qquad
    (\bm{s}_t)_i\in\{-1,0,+1\}
    \quad \forall i,
\end{aligned}
\label{eq:prelim_turbo_sparse}
\end{equation}
here $\bm{s}_t$ is a sparse coefficient vector.
Exploiting the near-orthogonality of high-dimensional Gaussian atoms, Turbo-DDCM selects the $M$ atoms with the largest absolute inner products with $\bm{r}_t$, avoiding iterative matching pursuit. Their coefficients are set to the signs of these inner products, and the selected combination is then normalized as
\begin{equation}
    \bm{z}_t^{'}
    =
    \frac{\bm{C}_t\bm{s}_t^{*}}
    {\operatorname{std}\!\left(\bm{C}_t\bm{s}_t^{*}\right)},
\label{eq:prelim_turbo_noise}
\end{equation}
where $\operatorname{std}(\cdot)$ denotes the sample standard deviation of the vector entries.
The resulting noise replaces $\bm{z}_t^{'}$
in Eq.~\eqref{eq:prelim_reverse}.

Moreover, Turbo-DDCM encodes the selected atom indices as an unordered
combination to reduce bitrate and uses deterministic
DDIM~\cite{song2021ddim} updates in the final denoising steps,
which require no additional noise information.

\begin{figure}[t]
    \centering
    \includegraphics[width=\linewidth]{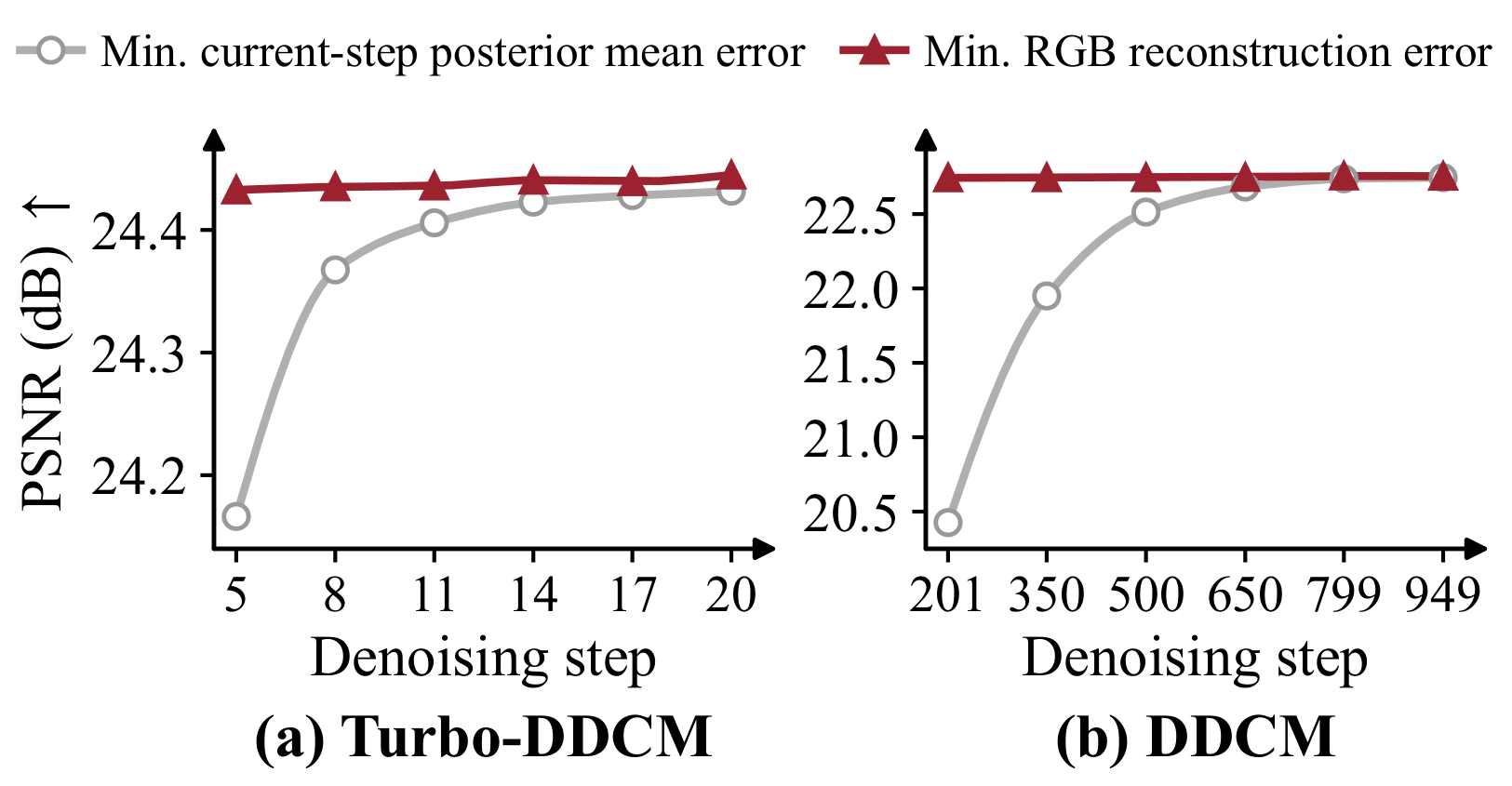}
    \caption{\textbf{Effect of atom selection on final reconstruction quality.} At each evaluated timestep, we compare atom combinations selected from the same codebook by minimizing the current-step posterior mean error (gray) or the RGB reconstruction error (red).}
    \vspace{-8pt}
    \label{fig:motivation_psnr_steps}
\end{figure}

To examine whether minimizing the error at the current
denoising step leads to the best final reconstruction,
we compare two selection criteria over the same candidate
atom combinations.
We fix the current latent and the subsequent noise sequence,
changing only the atom combination at the inspected step.
One criterion minimizes the current-step posterior mean error,
while the other selects the candidate with the highest final
PSNR after completing denoising.
As shown in Fig.~\ref{fig:motivation_psnr_steps}, the first
criterion yields lower final PSNR on average, with a generally
larger gap at earlier denoising steps.
This discrepancy shows that minimizing the current-step error does not necessarily yield the best final reconstruction among the evaluated atom combinations. This observation motivates incorporating future denoising information into current codebook atom selection.

We therefore use future denoising responses to evaluate current
atom combinations in the earlier denoising steps.
As denoising approaches completion, we extend this guidance
to image reconstruction through RGB reconstruction feedback,
using image-domain reconstruction error to guide atom selection
in the final denoising steps.
\section{Method}
\label{sec:method}

We introduce Foresight-DDCM, which incorporates future denoising information into current codebook atom selection through three components. In the earlier denoising steps, future-step lookahead (FSL) evaluates how the current atom combination affects subsequent denoising. Future-to-current gradient transfer (FCGT) then backpropagates the FSL loss gradient to the current noise combination and converts it into atom replacement scores. In the final denoising steps, RGB reconstruction feedback (RGB-FB) uses image-domain reconstruction error to guide atom selection. 
Together, these components form a framework that guides current codebook selection using both future denoising responses and image-domain reconstruction feedback, as illustrated in Fig.~\ref{fig:lookahead_overview}. The pseudo-code is provided in Appendix~\ref{app:Pseudocode}.

\subsection{Future-Step Lookahead (FSL)}
\label{sec:fsl}

FSL evaluates how the current atom selection affects the subsequent denoising trajectory. We formulate the corresponding FSL loss below and use this two-step configuration throughout our experiments.

Let $\bm{z}_t^{'}$ denote the normalized noise formed by a selected codebook noise combination, as in Eq.~\eqref{eq:prelim_turbo_noise}. Using Eqs.~\eqref{eq:prelim_ab} and~\eqref{eq:prelim_reverse}, the reverse update with $\bm{z}_t^{'}$ gives
\begin{equation}
    \widehat{\bm{x}}_{t-1}(\bm{z}_t^{'})
    =
    A_t\widehat{\bm{x}}_{0|t}
    +B_t\bm{x}_t+\sigma_t\bm{z}_t^{'}.
\label{eq:method_candidate_state}
\end{equation}

Substituting the target latent $\bm{x}_0$ for the clean-latent
prediction in Eq.~\eqref{eq:prelim_ab} gives the target posterior mean:
\begin{equation}
    \bm{m}_{t-1}^{\mathrm{target}}
    =
    A_t\bm{x}_0+B_t\bm{x}_t.
\label{eq:method_target_mean}
\end{equation}
The difference between the target posterior mean and the latent updated is
\begin{equation}
\begin{aligned}
    \bm{e}_{t-1}(\bm{z}_t')
    &=
    \bm{m}_{t-1}^{\mathrm{target}}
    -\widehat{\bm{x}}_{t-1}(\bm{z}_t')\\
    &=
    A_t\bm{r}_t-\sigma_t\bm{z}_t',
\end{aligned}
\label{eq:method_first_error}
\end{equation}
where $\bm{r}_t$ is defined in Eq.~\eqref{eq:k_t}. 

To evaluate how the atom combination affects subsequent denoising, the encoder applies the denoiser to the updated latent and computes the resulting prediction residual:
\begin{equation}
\begin{aligned}
    \widehat{\bm{x}}_{0|t-1}(\bm{z}_t^{'})
    &=
    f_{\theta}\!\left(
    \widehat{\bm{x}}_{t-1}(\bm{z}_t^{'}),t-1\right),\\
    \bm{r}_{t-1}(\bm{z}_t^{'})
    &=
    \bm{x}_0-\widehat{\bm{x}}_{0|t-1}(\bm{z}_t^{'}).
\end{aligned}
\label{eq:method_future_prediction}
\end{equation}

Using Eq.~\eqref{eq:prelim_ab}, we compute the target posterior
mean at timestep $t-2$ from $\bm{x}_0$ and
$\bm{m}_{t-1}^{\mathrm{target}}$.
We then compare it with the reverse mean computed from the updated
latent and its clean-latent prediction, yielding the two-step error:
\begin{equation}
\begin{aligned}
    \bm{\Delta}_2(\bm{z}_t')
    &=
    \left(
    A_{t-1}\bm{x}_0
    +B_{t-1}\bm{m}_{t-1}^{\mathrm{target}}
    \right)\\
    &\quad-
    \left(
    A_{t-1}\widehat{\bm{x}}_{0|t-1}(\bm{z}_t')
    +B_{t-1}\widehat{\bm{x}}_{t-1}(\bm{z}_t')
    \right)\\
    &=
    A_{t-1}\bm{r}_{t-1}(\bm{z}_t')
    +B_{t-1}\bm{e}_{t-1}(\bm{z}_t').
\end{aligned}
\label{eq:method_two_step_error}
\end{equation}

The first term captures the prediction error at the next timestep, while the second accounts for the current codebook approximation error propagated through the state transition.
We therefore define the FSL loss as the squared $\ell_2$ norm of the posterior mean error:
\begin{equation}
    \mathcal{L}_{\mathrm{FSL}}(\bm{z}_t^{'})
    =
    \left\|\bm{\Delta}_2(\bm{z}_t^{'})\right\|_2^2.
\label{eq:method_two_step_objective}
\end{equation}

\begin{figure*}
    \centering
    \includegraphics[width=\textwidth]{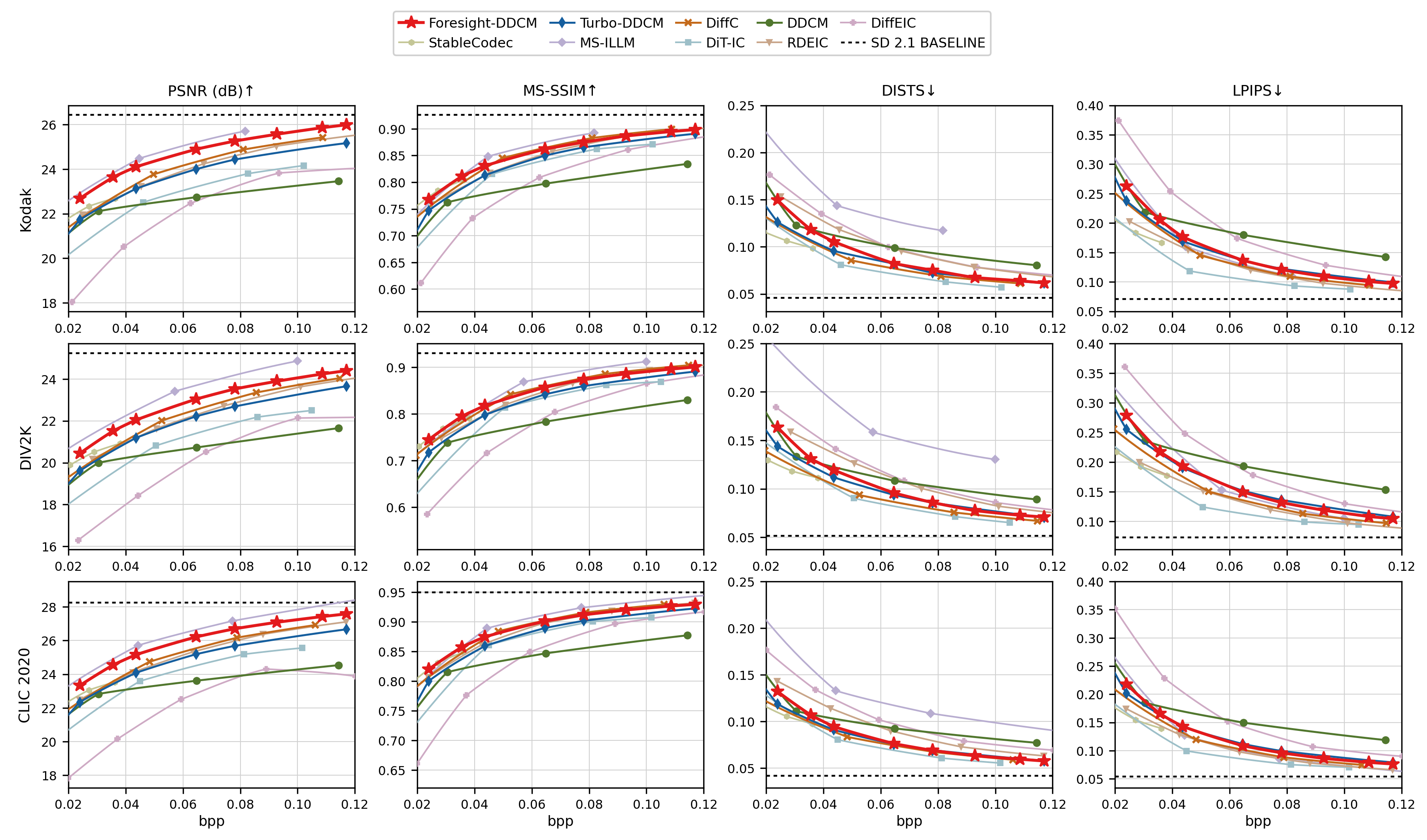}
    \vspace{-15pt}
    \caption{Rate-distortion and rate-perception curve comparisons of different methods on the CLIC 2020, DIV2K and Kodak datasets.}
    \label{fig:replot_result_linear}
    \vspace{-5pt}
\end{figure*}

\subsection{FCGT for Discrete Atom Selection}
\label{sec:fcgt}

Although FSL provides a criterion for evaluating atom combinations, applying it to discrete codebook selection presents two challenges. Atom indices and signs cannot be updated directly using the loss gradient, while evaluating each replacement combination requires repeated denoiser evaluations.
To address these challenges, we introduce FCGT, which converts
the negative gradient of the FSL loss with respect to the
continuous noise combination into atom replacement scores.

To obtain this descent direction, we express the noise as a
continuous function of the unnormalized atom combination.
Let $\bm{w}_t$ denote the unnormalized noise corresponding
to $\bm{z}_t'$:
\begin{equation}
    \bm{w}_t
    =
    \sum_{k=1}^{K}
    (\bm{s}_t)_k \bm{c}_t^{(k)},
    \qquad
    \bm{z}_t'=\mathcal{N}(\bm{w}_t).
\label{eq:method_continuous_combination}
\end{equation}
Here, $\mathcal{N}(\cdot)$ denotes division by the sample standard
deviation, as in Eq.~\eqref{eq:prelim_turbo_noise}.
We then treat the FSL loss as a function of $\bm{w}_t$
and compute its negative gradient:
\begin{equation}
    \bm{g}_t^{\mathrm{FSL}}
    =
    -\nabla_{\bm{w}_t}
    \mathcal{L}_{\mathrm{FSL}}\!\left(\mathcal{N}(\bm{w}_t)\right).
\label{eq:method_fcgt_direction}
\end{equation}

FCGT computes this gradient using vector--Jacobian products
(VJPs)~\cite{baydin2018automatic}, backpropagating through the
denoiser at timestep $t-1$, the state transition, and noise
normalization to $\bm{w}_t$
(see Appendix~\ref{app:fcgt} for the derivation).

We then compute the replacement score $q_{t,k}$ for each atom
by taking its inner product with the resulting descent direction
$\bm{g}_t^{\mathrm{FSL}}$.
Using these scores, we update the atom combination and normalize
the updated combination to obtain $\bm{z}_t^*$.
We then perform the reverse update with this noise:
\begin{equation}
\begin{gathered}
    q_{t,k}
    =
    \left\langle
    \bm{c}_t^{(k)},\bm{g}_t^{\mathrm{FSL}}
    \right\rangle,
    \\
    \widehat{\bm{x}}_{t-1}(\bm{z}_t^*)
    =
    A_t\widehat{\bm{x}}_{0|t}
    +B_t\bm{x}_t+\sigma_t\bm{z}_t^*.
\end{gathered}
\label{eq:method_new_x_t-1}
\end{equation}

Each search round requires only one VJP to obtain the descent
direction, which is then used to score all codebook atoms.
These scores allow the FSL loss to guide discrete atom selection without evaluating every possible replacement combination.

Specifically, the encoder initializes the search with a top-$M$
combination based on the current residual, then performs $q$
search rounds with the following steps:
\textbf{(1)} Compute the atom replacement scores $q_{t,k}$
using FCGT.
\textbf{(2)} Remove the $n$ atoms in the current combination
with the lowest signed contributions $(\bm{s}_t)_k q_{t,k}$.
\textbf{(3)} Insert the $n$ atoms outside the current combination
with the largest $|q_{t,k}|$ and set their coefficients
to the signs of their scores.
\textbf{(4)} Use the updated combination to recompute the
reverse update and initialize the next search round.

\subsection{RGB Reconstruction Feedback (RGB-FB)}
\label{sec:rgb_feedback}

FSL and FCGT guide atom selection in the earlier denoising steps
using future denoising information in latent space.
To extend this guidance to image reconstruction, we introduce
RGB reconstruction feedback in the final $r$ denoising steps
that involve codebook atom selection.
Given the current clean-latent prediction
$\widehat{\bm{x}}_{0|t}$, the RGB reconstruction loss is defined as

\begin{equation}
    \mathcal{L}_{\mathrm{RGB}}(\widehat{\bm{x}}_{0|t})
    =
    \left\|D(\widehat{\bm{x}}_{0|t})-\bm{y}\right\|_2^2,
\end{equation}
where $D$ is the VAE
decoder~\cite{kingma2014autoencoding,rombach2022highresolution}
and $\bm{y}$ is the original RGB image.
Backpropagating this loss through the decoder gives
a descent direction in latent space:
\begin{equation}
    \bm{g}^{\mathrm{RGB}}_t
    =
    -\nabla_{\widehat{\bm{x}}_{0|t}}
    \mathcal{L}_{\mathrm{RGB}}(\widehat{\bm{x}}_{0|t}).
\end{equation}
This direction and the current residual are normalized
separately and combined as
\begin{equation}
    \widetilde{\bm{r}}_t
    =
    \mathcal{N}(\bm{r}_t)
    +
    \mathcal{N}(\bm{g}^{\mathrm{RGB}}_t),
\end{equation}
where $\mathcal{N}(\cdot)$ denotes the same standard-deviation
normalization used in Eq.~\eqref{eq:prelim_turbo_noise}.

The $M$ atoms with the largest absolute inner products
with the fused direction $\widetilde{\bm{r}}_t$ are selected,
giving the index set
\begin{equation}
    \mathcal{S}_t^*
    =
    \operatorname{TopM}_{k\in\{1,\ldots,K\}}
    \left|
    \left\langle
    \bm{c}_t^{(k)},\widetilde{\bm{r}}_t
    \right\rangle
    \right|.
\end{equation}
The coefficients of the selected atoms take the signs
of their inner products, and the resulting combination
is normalized as in Eq.~\eqref{eq:prelim_turbo_noise}.
The gradient derivation for RGB-FB is provided
in Appendix~\ref{app:rgb}.
\section{Experiments}
\label{sec:experiment}


\subsection{Experimental Setup}


\textbf{Datasets.}
We evaluate Foresight-DDCM on Kodak~\cite{franzen1999kodak} (24 images), the DIV2K validation set~\cite{agustsson2017ntire} (100 images), and the CLIC 2020 Professional test set~\cite{toderici2020clic} (428 images). As in Turbo-DDCM~\cite{vaisman2026turbo}, we evaluate all images at a resolution of $512\times512$ pixels. We center-crop Kodak images directly. For DIV2K and CLIC 2020, we first resize each image so that its shorter side is 512 pixels, then extract a center crop.

\textbf{Metrics.}
We evaluate rate-distortion-perception performance~\cite{blau2019rethinking} using bits per pixel (bpp) for bitrate, PSNR and MS-SSIM~\cite{wang2003multiscale} for reconstruction fidelity, and LPIPS~\cite{zhang2018unreasonable} and DISTS~\cite{ding2022dists} for perceptual distortion.

\textbf{Baselines.}
We compare our method with three zero-shot diffusion-based compression methods: DiffC~\cite{vonderfecht2025lossy}, DDCM~\cite{ohayon2025ddcm}, and Turbo-DDCM~\cite{vaisman2026turbo}. Training-based baselines using pretrained diffusion models include DiffEIC~\cite{li2024diffeic}, RDEIC~\cite{li2025rdeic}, DiT-IC~\cite{shi2026ditic}, and StableCodec~\cite{zhang2025stablecodec}. MS-ILLM~\cite{muckley2023illm} is also included as a compression model trained from scratch. We plan to include TC-DDCM~\cite{zhang2026tcddcm} and H-DDCM~\cite{ronai2026hddcm} in future evaluations once their official implementations become available.

\textbf{Evaluation Protocol.}
We obtain all baseline results by running the corresponding publicly available implementations on the same preprocessed test images. All zero-shot methods use the same pretrained Stable Diffusion 2.1 Base backbone~\cite{rombach2022highresolution}. Further details on model checkpoints and inference settings are provided in Appendix~\ref{app:experiments}.

\begin{table}
    \small
    \setlength{\tabcolsep}{4pt}
    \renewcommand{\arraystretch}{1.2}
    \vspace{0pt}
    \centering
    \caption{Component ablation of FSL and RGB-FB.}
    \vspace{-3pt}
    \label{tab:ablation}

    \begin{tabular}{cccccc}
        \toprule
        \makecell[c]{FSL}
        & \makecell[c]{RGB-FB}
        & \makecell[c]{PSNR $\uparrow$}
        & \makecell[c]{MS-SSIM $\uparrow$}
        & \makecell[c]{LPIPS $\downarrow$}
        & \makecell[c]{DISTS $\downarrow$} \\
        \bottomrule
        \midrule
        \xmark & \xmark
        & 24.39 & 0.865 & 0.122 & 0.073 \\
        \cmark & \xmark
        & 24.56 & 0.868 & 0.120 & \textbf{0.073} \\
        \xmark & \cmark
        & 25.18 & 0.873 & 0.123 & 0.073 \\
        \rowcolor{gray!20}
        \cmark & \cmark
        & \textbf{25.29}
        & \textbf{0.875}
        & \textbf{0.120}
        & 0.075 \\
        \bottomrule
    \end{tabular}
    \vspace{-3pt}
\end{table}

\begin{table}
    \small
    \setlength{\tabcolsep}{4pt}
    \renewcommand{\arraystretch}{1.2}
    \vspace{0pt}
    \centering
    \caption{DiffC transfer results (BD-rate (\%) $\downarrow$~\cite{bjontegaard2001bd}).}
    \vspace{-3pt}
    \label{tab:fanyong}
    \begin{tabular}{lcccc}
        \toprule
        Model Variants   & PSNR      & MS-SSIM  & LPIPS    & DISTS    \\
        \midrule
        \midrule
        DiffC~\cite{vonderfecht2025lossy}  & 0    & 0   & 0   & 0     \\
        + FSL \& RGB-FB  & -14.40  & -5.84  & 1.45   & 3.26   \\
        \bottomrule
    \end{tabular}
    \vspace{-3pt}
\end{table}

\subsection{Main Results}

\textbf{Rate-Distortion-Perception Performance.}
Fig.~\ref{fig:replot_result_linear} shows the rate-distortion-perception
performance on Kodak24, DIV2K, and CLIC 2020.

Compared with zero-shot methods, Foresight-DDCM achieves
higher PSNR and MS-SSIM than DDCM and Turbo-DDCM across
most evaluated bitrates.
Relative to Turbo-DDCM, it achieves average BD-rate reductions
of $31.4\%$ for PSNR and $15.9\%$ for MS-SSIM across the three
test datasets.
It also outperforms DiffC in PSNR on all three datasets,
particularly at low and medium bitrates, while maintaining
comparable MS-SSIM.
For perceptual distortion, Foresight-DDCM achieves lower LPIPS
and DISTS than DDCM at medium and high bitrates,
and its differences from DiffC narrow at high bitrates.

Compared with training-based methods, Foresight-DDCM achieves
higher PSNR and MS-SSIM than DiffEIC, RDEIC, StableCodec,
and DiT-IC across most of the overlapping bitrate range.
It also maintains competitive perceptual quality,
while retaining the zero-shot advantage of reusing the same
pretrained diffusion backbone across tasks.
Additional evaluations are provided in
Appendix~\ref{app:additional_results}.

\begin{table}[t]
    \small
    \setlength{\tabcolsep}{3pt}
    \renewcommand{\arraystretch}{1.2}
    \vspace{0pt}
    \centering
    \caption{Runtime and PSNR BD-rate relative to DDCM.}
    \vspace{-3pt}
    \label{tab:complexity}
    \begin{tabular}{lcccc}
        \toprule
        Method
        & \makecell{Enc.\\T (s) $\downarrow$}
        & \makecell{Dec.\\T (s) $\downarrow$}
        & \makecell{Round-trip\\T (s) $\downarrow$}
        & \makecell{PSNR\\BD-rate (\%) $\downarrow$} \\
        \midrule
        \rowcolor{gray!12}
        Foresight-DDCM
        & 4.657 & 0.734 & 5.391 & \textbf{-67.18} \\
        Turbo-DDCM
        & \textbf{0.392} & \textbf{0.671}
        & \textbf{1.063} & -16.61 \\
        DiffC
        & 3.248 & 2.346 & 5.594 & -23.50 \\
        DDCM
        & 14.557 & 13.979 & 28.536 & 0.00 \\
        \bottomrule
    \end{tabular}
    \vspace{-3pt}
\end{table}

\begin{table}[t]
    \centering
    \vspace{0pt}
    \small
    \setlength{\tabcolsep}{4pt}
    \renewcommand{\arraystretch}{1.2}
    \caption{FCGT screening ablation with FSL and RGB-FB.}
    \vspace{-3pt}
    \label{tab:fcgt_ablation}
    \begin{tabular}{lccc}
        \toprule
        Selection strategy
        & PSNR $\uparrow$
        & LPIPS $\downarrow$
        & Enc. T (s) $\downarrow$ \\
        \midrule
        Random screening
        & 25.19 & 0.123 & \textbf{2.341} \\
        \makecell[l]{Direct candidate evaluation}
        & \textbf{25.29} & \textbf{0.120} & 72.030 \\
        \rowcolor{gray!12}
        FCGT screening (Ours)
        & \textbf{25.29} & \textbf{0.120} & 4.657 \\
        \bottomrule
    \end{tabular}
    \vspace{-3pt}
\end{table}

\textbf{Qualitative Comparisons.}
Fig.~\ref{fig:intro} compares reconstructions at low bitrates.
DiffC and DiffEIC produce smoother reconstructions, in which
small roof-window details and window boundaries are less distinct.
DiT-IC reconstructs visible details, but some window shapes
and facade patterns differ from those in the original image.
At the same bitrate of $0.044$~bpp, Foresight-DDCM retains finer roof-window
details and reconstructs sharper facade-window boundaries
than Turbo-DDCM.
These results illustrate its ability to preserve local details
along with the overall building structure under limited bitrates.
Additional visual comparisons are provided in Appendix Fig.~\ref{fig:qualitative_comparison_app}.

\textbf{Generalizability Analysis.}
We apply FSL and RGB-FB jointly to DiffC~\cite{vonderfecht2025lossy}
to assess their applicability across zero-shot compression frameworks.
As shown in Table~\ref{tab:fanyong}, the combined configuration
reduces BD-rate by $14.40\%$ for PSNR and $5.84\%$ for MS-SSIM relative to the original DiffC configuration, while remaining competitive in terms of LPIPS and DISTS.
These reductions indicate that the proposed guidance also improves
bitrate efficiency at comparable reconstruction fidelity in DiffC.
Detailed results for the individual components are provided
in Appendix~\ref{app:diffc_transfer}.

\subsection{Ablation Studies and Complexity Analysis}
\label{sec:ablation}

\textbf{Performance Ablation.}
Table~\ref{tab:ablation} examines the contributions of FSL
and RGB-FB to reconstruction quality.
FSL improves PSNR and MS-SSIM and reduces LPIPS,
showing that future denoising responses help guide atom selection.
RGB-FB yields larger fidelity gains through image-domain
feedback in the final denoising steps, with a slight increase
in LPIPS.
Combining both components achieves the highest PSNR and MS-SSIM,
improving PSNR by $0.90$~dB over the baseline and matching
the lowest LPIPS, although DISTS increases slightly.

\textbf{Complexity Analysis.}
Table~\ref{tab:complexity} compares the runtime of zero-shot
methods per $512\times512$ image on a single NVIDIA RTX PRO 6000 GPU. Foresight-DDCM reduces round-trip time by $3.6\%$ compared with DiffC and by $81.1\%$ compared with DDCM. Moreover, Foresight-DDCM achieves a $34.81\%$ PSNR BD-rate reduction relative to Turbo-DDCM with comparable decoding time.

On the encoding side, we use FCGT to keep the computational
cost of lookahead-guided atom selection manageable.
Table~\ref{tab:fcgt_ablation} evaluates whether FCGT can
reduce this cost while preserving reconstruction quality.
Compared with random screening, FCGT achieves better
reconstruction quality.
Meanwhile, direct candidate evaluation achieves comparable
quality but requires a separate denoiser evaluation for each
candidate atom combination.
FCGT uses the FSL loss gradient to score codebook atoms,
matching the PSNR and LPIPS of direct evaluation at the
reported precision with an encoding speedup of approximately
$15.5\times$.
These results show that gradient-based screening substantially
reduces the computational cost of lookahead-guided atom selection
while maintaining reconstruction quality.

\subsection{Hyperparameter Analysis}
\begin{table}
    \small
    \setlength{\tabcolsep}{3.6pt}
    \renewcommand{\arraystretch}{1.2}
    \vspace{0pt}
    \centering
    \caption{Effect of the FSL hyperparameters $q$ and $n$.}
    \label{tab:TS_hyperparameter}

    \vspace{-3pt}
    \begin{tabular}{cccccc}
        \toprule
        Parameter & Value
        & PSNR $\uparrow$
        & MS-SSIM $\uparrow$
        & LPIPS $\downarrow$
        & DISTS $\downarrow$ \\
        \midrule
        \midrule
        $q$ & 1
        & 24.48 & 0.867 & 0.120 & 0.073 \\
        \rowcolor{gray!20}
        $q$ & 2
        & \textbf{24.56}
        & 0.868
        & 0.120
        & \textbf{0.072} \\
        $q$ & 3
        & 24.56 & \textbf{0.869} & \textbf{0.119} & \textbf{0.072} \\
        $q$ & 4
        & 24.53 & 0.867 & 0.121 & 0.073 \\
        \midrule
        $n$ & 5
        & 24.51 & 0.868 & \textbf{0.119} & 0.072 \\
        \rowcolor{gray!20}
        $n$ & 10
        & 24.56
        & \textbf{0.868}
        & 0.120
        & \textbf{0.072} \\
        $n$ & 15
        & 24.56 & 0.868 & 0.120 & 0.073 \\
        $n$ & 20
        & \textbf{24.57} & 0.867 & 0.121 & 0.072 \\
        \bottomrule
    \end{tabular}
\end{table}

\textbf{Lookahead Hyperparameters.}
Table~\ref{tab:TS_hyperparameter} examines the search rounds $q$
and the number of atoms replaced per round $n$.
Increasing $q$ to two improves reconstruction quality,
while further rounds provide little benefit or slightly
degrade performance.
Each additional round also requires a further lookahead
evaluation and gradient backpropagation at the encoder.
PSNR improves as $n$ increases to ten,
but larger replacements yield only marginal gains
and can worsen MS-SSIM and LPIPS.
We therefore use $q=2$ and $n=10$ to balance reconstruction
fidelity, perceptual distortion, and encoding cost.

\begin{figure}
    \includegraphics[width=0.9\linewidth]{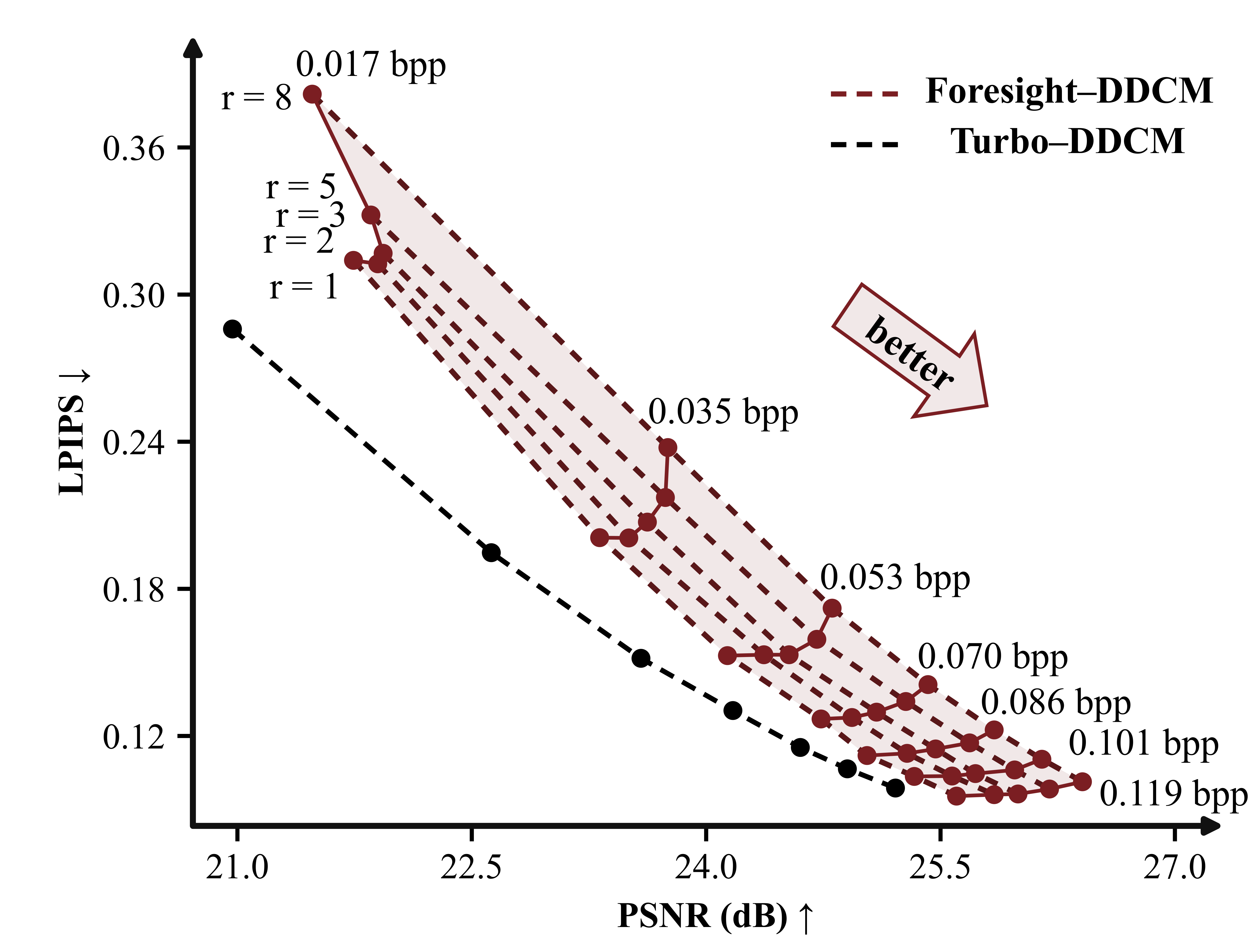}
    
    \caption{\textbf{Effect of the number of RGB feedback steps $r$.} Distortion--perception tradeoff on Kodak. Red dashed curves connect Foresight-DDCM results with the same $r$ across bitrates, while solid lines connect results at the same bitrate. The black dashed curve shows Turbo-DDCM.}
    \label{fig:r_param}
    \vspace{-8pt}
\end{figure}

\textbf{RGB Feedback Steps.}
Fig.~\ref{fig:r_param} shows how the number of RGB feedback
steps $r$ affects the distortion--perception tradeoff. Increasing $r$ extends image-domain feedback to earlier denoising steps. A moderate increase generally improves PSNR with little change in LPIPS. Extending feedback further yields diminishing PSNR gains and increases LPIPS.
At very low bitrates, applying feedback over too many steps
can even reduce PSNR, as observed at $0.017$~bpp.
We therefore set $r=3$ to balance reconstruction fidelity
and perceptual distortion across bitrates,
concentrating image-domain feedback in the final denoising steps.
\section{Conclusion}
\label{sec:conclusion}

We presented Foresight-DDCM, a trajectory-aware framework
for zero-shot diffusion-based image compression that extends
codebook atom selection beyond current residual matching.
FSL evaluates atom combinations using the future-step prediction
error and the current residual approximation error propagated
through the state transition.
FCGT transfers the FSL loss gradient to the current noise
combination and converts it into scores for discrete atom
replacement, enabling effective lookahead-guided search.
RGB-FB further uses RGB reconstruction error to guide atom
selection in the final denoising steps.
Experiments show average
BD-rate reductions of $31.4\%$ for PSNR and $15.9\%$ for
MS-SSIM relative to Turbo-DDCM, while maintaining competitive
perceptual quality and unchanged decoding complexity.
Finally, further fidelity gains on DiffC demonstrate the
applicability of the proposed guidance strategies
across zero-shot image compression frameworks.

\section*{LLM Usage Statement}
\label{sec:llm_usage}
\vspace*{-1pt}
ChatGPT was used to polish the English of the main paper and supplementary material (grammar, spelling, punctuation, and clarity) and to suggest revisions. The authors reviewed all suggestions and made the final decisions. No generative AI tools were used for research ideation, method development, code implementation, experiments, or generation of results.
\par

{
    \small
    \bibliographystyle{ieeenat_fullname}
    \bibliography{main}

\begin{thebibliography}{48}
\providecommand{\natexlab}[1]{#1}
\providecommand{\url}[1]{\texttt{#1}}
\expandafter\ifx\csname urlstyle\endcsname\relax
  \providecommand{\doi}[1]{doi: #1}\else
  \providecommand{\doi}{doi: \begingroup \urlstyle{rm}\Url}\fi

\bibitem[Agustsson and Timofte(2017)]{agustsson2017ntire}
Eirikur Agustsson and Radu Timofte.
\newblock {NTIRE} 2017 challenge on single image super-resolution: Dataset and
  study.
\newblock In \emph{CVPRW}, 2017.

\bibitem[Ball{\'e} et~al.(2017)Ball{\'e}, Laparra, and
  Simoncelli]{balle2017end}
Johannes Ball{\'e}, Valero Laparra, and Eero~P. Simoncelli.
\newblock End-to-end optimized image compression.
\newblock In \emph{ICLR}, 2017.

\bibitem[Ball{\'e} et~al.(2018)Ball{\'e}, Minnen, Singh, Hwang, and
  Johnston]{balle2018variational}
Johannes Ball{\'e}, David Minnen, Saurabh Singh, Sung~Jin Hwang, and Nick
  Johnston.
\newblock Variational image compression with a scale hyperprior.
\newblock In \emph{ICLR}, 2018.

\bibitem[Baydin et~al.(2018)Baydin, Pearlmutter, Radul, and
  Siskind]{baydin2018automatic}
Atilim~G{\"u}nes Baydin, Barak~A. Pearlmutter, Alexey~A. Radul, and Jeffrey~M.
  Siskind.
\newblock Automatic differentiation in machine learning: A survey.
\newblock \emph{Journal of Machine Learning Research}, 18\penalty0
  (153):\penalty0 1--43, 2018.

\bibitem[Ben-Hamu et~al.(2024)Ben-Hamu, Puny, Gat, Karrer, Singer, and
  Lipman]{benhamu2024dflow}
Heli Ben-Hamu, Omri Puny, Itai Gat, Brian Karrer, Uriel Singer, and Yaron
  Lipman.
\newblock {D-Flow}: Differentiating through flows for controlled generation.
\newblock In \emph{ICML}, pages 3462--3483. PMLR, 2024.

\bibitem[Bj{\o}ntegaard(2001)]{bjontegaard2001bd}
Gisle Bj{\o}ntegaard.
\newblock Calculation of average {PSNR} differences between {RD}-curves.
\newblock ITU-T SG16 Q.6 Document {VCEG-M33}, 2001.

\bibitem[Blau and Michaeli(2019)]{blau2019rethinking}
Yochai Blau and Tomer Michaeli.
\newblock Rethinking lossy compression: The rate-distortion-perception
  tradeoff.
\newblock In \emph{ICML}, pages 675--685, 2019.

\bibitem[Careil et~al.(2024)Careil, Muckley, Verbeek, and
  Lathuili{\`e}re]{careil2024perco}
Marl{\`e}ne Careil, Matthew~J. Muckley, Jakob Verbeek, and St{\'e}phane
  Lathuili{\`e}re.
\newblock Towards image compression with perfect realism at ultra-low bitrates.
\newblock In \emph{ICLR}, 2024.

\bibitem[Chen and Mo(2022)]{chen2022pyiqa}
Chaofeng Chen and Jiadi Mo.
\newblock {IQA-PyTorch}: {PyTorch} toolbox for image quality assessment.
\newblock \url{https://github.com/chaofengc/IQA-PyTorch}, 2022.

\bibitem[Ding et~al.(2022)Ding, Ma, Wang, and Simoncelli]{ding2022dists}
Keyan Ding, Kede Ma, Shiqi Wang, and Eero~P. Simoncelli.
\newblock Image quality assessment: Unifying structure and texture similarity.
\newblock \emph{IEEE Transactions on Pattern Analysis and Machine
  Intelligence}, 44\penalty0 (5):\penalty0 2567--2581, 2022.

\bibitem[Elata et~al.(2025)Elata, Michaeli, and Elad]{elata2024zero}
Noam Elata, Tomer Michaeli, and Michael Elad.
\newblock {PSC}: Posterior sampling-based compression.
\newblock \emph{Transactions on Machine Learning Research}, 2025.

\bibitem[Franzen(1999)]{franzen1999kodak}
Rich Franzen.
\newblock Kodak lossless true color image suite.
\newblock \url{https://r0k.us/graphics/kodak/}, 1999.

\bibitem[Ghouse et~al.(2023)Ghouse, Petersen, Wiggers, Xu, and
  Sauti{\`e}re]{ghouse2023residual}
Noor~Fathima Ghouse, Jens Petersen, Auke Wiggers, Tianlin Xu, and Guillaume
  Sauti{\`e}re.
\newblock A residual diffusion model for high perceptual quality codec
  augmentation.
\newblock arXiv:2301.05489, 2023.

\bibitem[He et~al.(2022)He, Yang, Peng, Ma, Qin, and Wang]{he2022elic}
Dailan He, Ziming Yang, Weikun Peng, Rui Ma, Hongwei Qin, and Yan Wang.
\newblock {ELIC}: Efficient learned image compression with unevenly grouped
  space-channel contextual adaptive coding.
\newblock In \emph{CVPR}, pages 5718--5727, 2022.

\bibitem[Ho et~al.(2020)Ho, Jain, and Abbeel]{ho2020ddpm}
Jonathan Ho, Ajay Jain, and Pieter Abbeel.
\newblock Denoising diffusion probabilistic models.
\newblock In \emph{NeurIPS}, 2020.

\bibitem[Karras et~al.(2022)Karras, Aittala, Aila, and
  Laine]{karras2022elucidating}
Tero Karras, Miika Aittala, Timo Aila, and Samuli Laine.
\newblock Elucidating the design space of diffusion-based generative models.
\newblock In \emph{NeurIPS}, pages 26565--26577, 2022.

\bibitem[Kim et~al.(2026)Kim, Shin, Na, Park, Kim, and Moon]{kim2026lidar}
Yeongmin Kim, Donghyeok Shin, Byeonghu Na, Minsang Park, Richard~Lee Kim, and
  Il-Chul Moon.
\newblock Lookahead sample reward guidance for test-time scaling of diffusion
  models.
\newblock In \emph{ICML}, pages 58969--58995. PMLR, 2026.

\bibitem[Kingma and Welling(2014)]{kingma2014autoencoding}
Diederik~P. Kingma and Max Welling.
\newblock Auto-encoding variational {Bayes}.
\newblock In \emph{ICLR}, 2014.

\bibitem[K{\"o}rber et~al.(2024)K{\"o}rber, Kromer, Siebert, Hauke,
  Mueller-Gritschneder, and Schuller]{korber2024perco}
Nikolai K{\"o}rber, Eduard Kromer, Andreas Siebert, Sascha Hauke, Daniel
  Mueller-Gritschneder, and Bj{\"o}rn Schuller.
\newblock {PerCo (SD)}: Open perceptual compression.
\newblock In \emph{NeurIPS Workshop on Machine Learning and Compression}, 2024.

\bibitem[Li and Ji(2020)]{li2020neural}
Xiang Li and Shihao Ji.
\newblock Neural image compression and explanation.
\newblock \emph{IEEE Access}, 8:\penalty0 214605--214615, 2020.

\bibitem[Li et~al.(2025{\natexlab{a}})Li, Zhou, Wei, Ge, and
  Jiang]{li2024diffeic}
Zhiyuan Li, Yanhui Zhou, Hao Wei, Chenyang Ge, and Jingwen Jiang.
\newblock Toward extreme image compression with latent feature guidance and
  diffusion prior.
\newblock \emph{IEEE Transactions on Circuits and Systems for Video
  Technology}, 35\penalty0 (1):\penalty0 888--899, 2025{\natexlab{a}}.

\bibitem[Li et~al.(2025{\natexlab{b}})Li, Zhou, Wei, Ge, and Mian]{li2025rdeic}
Zhiyuan Li, Yanhui Zhou, Hao Wei, Chenyang Ge, and Ajmal Mian.
\newblock {RDEIC}: Accelerating diffusion-based extreme image compression with
  relay residual diffusion.
\newblock \emph{IEEE TCSVT}, 2025{\natexlab{b}}.

\bibitem[Mallat and Zhang(1993)]{mallat1993matching}
St{\'e}phane~G. Mallat and Zhifeng Zhang.
\newblock Matching pursuits with time-frequency dictionaries.
\newblock \emph{IEEE Transactions on Signal Processing}, 41\penalty0
  (12):\penalty0 3397--3415, 1993.

\bibitem[Minnen et~al.(2018)Minnen, Ball{\'e}, and Toderici]{minnen2018joint}
David Minnen, Johannes Ball{\'e}, and George~D. Toderici.
\newblock Joint autoregressive and hierarchical priors for learned image
  compression.
\newblock In \emph{NeurIPS}, 2018.

\bibitem[Muckley et~al.(2023)Muckley, El-Nouby, Ullrich, J{\'e}gou, and
  Verbeek]{muckley2023illm}
Matthew~J. Muckley, Alaaeldin El-Nouby, Karen Ullrich, Herv{\'e} J{\'e}gou, and
  Jakob Verbeek.
\newblock Improving statistical fidelity for neural image compression with
  implicit local likelihood models.
\newblock In \emph{ICML}, pages 25426--25443, 2023.

\bibitem[Nichol and Dhariwal(2021)]{nichol2021improved}
Alexander~Quinn Nichol and Prafulla Dhariwal.
\newblock Improved denoising diffusion probabilistic models.
\newblock In \emph{ICML}, pages 8162--8171, 2021.

\bibitem[Ohayon et~al.(2025)Ohayon, Manor, Michaeli, and Elad]{ohayon2025ddcm}
Guy Ohayon, Hila Manor, Tomer Michaeli, and Michael Elad.
\newblock Compressed image generation with denoising diffusion codebook models.
\newblock In \emph{ICML}, pages 47044--47089, 2025.

\bibitem[Park et~al.(2026)Park, Lee, and Ko]{park2026single}
Chanung Park, Joo~Chan Lee, and Jong~Hwan Ko.
\newblock Single-step diffusion for image compression at ultra-low bitrates.
\newblock In \emph{WACV}, pages 6391--6400, 2026.

\bibitem[Peebles and Xie(2023)]{peebles2023scalable}
William Peebles and Saining Xie.
\newblock Scalable diffusion models with transformers.
\newblock In \emph{ICCV}, pages 4195--4205, 2023.

\bibitem[Rombach et~al.(2022)Rombach, Blattmann, Lorenz, Esser, and
  Ommer]{rombach2022highresolution}
Robin Rombach, Andreas Blattmann, Dominik Lorenz, Patrick Esser, and Bj{\"o}rn
  Ommer.
\newblock High-resolution image synthesis with latent diffusion models.
\newblock In \emph{CVPR}, 2022.

\bibitem[Ronai et~al.(2026)Ronai, Kulikov, and Michaeli]{ronai2026hddcm}
Or Ronai, Vladimir Kulikov, and Tomer Michaeli.
\newblock {H-DDCM}: Hadamard codebooks for fast generative image and video
  compression.
\newblock \emph{arXiv preprint arXiv:2610.18125}, 2026.

\bibitem[Shi et~al.(2026)Shi, Lu, Li, Ke, Zhang, and Ma]{shi2026ditic}
Junqi Shi, Ming Lu, Xingchen Li, Anle Ke, Ruiqi Zhang, and Zhan Ma.
\newblock {DiT-IC}: Aligned diffusion transformer for efficient image
  compression.
\newblock In \emph{CVPR}, 2026.

\bibitem[Sohl-Dickstein et~al.(2015)Sohl-Dickstein, Weiss, Maheswaranathan, and
  Ganguli]{sohl2015deep}
Jascha Sohl-Dickstein, Eric Weiss, Niru Maheswaranathan, and Surya Ganguli.
\newblock Deep unsupervised learning using nonequilibrium thermodynamics.
\newblock In \emph{ICML}, pages 2256--2265, 2015.

\bibitem[Song et~al.(2021{\natexlab{a}})Song, Meng, and Ermon]{song2021ddim}
Jiaming Song, Chenlin Meng, and Stefano Ermon.
\newblock Denoising diffusion implicit models.
\newblock In \emph{ICLR}, 2021{\natexlab{a}}.

\bibitem[Song et~al.(2021{\natexlab{b}})Song, Sohl-Dickstein, Kingma, Kumar,
  Ermon, and Poole]{song2021score}
Yang Song, Jascha Sohl-Dickstein, Diederik~P. Kingma, Abhishek Kumar, Stefano
  Ermon, and Ben Poole.
\newblock Score-based generative modeling through stochastic differential
  equations.
\newblock In \emph{ICLR}, 2021{\natexlab{b}}.

\bibitem[Theis and Yosri(2022)]{theis2022communication}
Lucas Theis and Noureldin Yosri.
\newblock Algorithms for the communication of samples.
\newblock In \emph{ICML}, 2022.

\bibitem[Theis et~al.(2022)Theis, Salimans, Hoffman, and
  Mentzer]{theis2022lossy}
Lucas Theis, Tim Salimans, Matthias~D. Hoffman, and Fabian Mentzer.
\newblock Lossy compression with {Gaussian} diffusion.
\newblock arXiv:2206.08889, 2022.

\bibitem[Toderici et~al.(2017)Toderici, Vincent, Johnston, Hwang, Minnen, Shor,
  and Covell]{toderici2017full}
George Toderici, Damien Vincent, Nick Johnston, Sung~Jin Hwang, David Minnen,
  Joel Shor, and Michele Covell.
\newblock Full resolution image compression with recurrent neural networks.
\newblock In \emph{CVPR}, 2017.

\bibitem[Toderici et~al.(2020)Toderici, Shi, Timofte, Theis, Ball{\'e},
  Agustsson, Johnston, and Mentzer]{toderici2020clic}
George Toderici, Wenzhe Shi, Radu Timofte, Lucas Theis, Johannes Ball{\'e},
  Eirikur Agustsson, Nick Johnston, and Fabian Mentzer.
\newblock Workshop and challenge on learned image compression ({CLIC 2020}).
\newblock \url{https://www.compression.cc}, 2020.

\bibitem[Vaisman et~al.(2026)Vaisman, Ohayon, Manor, Elad, and
  Michaeli]{vaisman2026turbo}
Amit Vaisman, Guy Ohayon, Hila Manor, Michael Elad, and Tomer Michaeli.
\newblock {Turbo-DDCM}: Fast and flexible zero-shot diffusion-based image
  compression.
\newblock In \emph{ICLR}, 2026.

\bibitem[Vonderfecht and Liu(2025)]{vonderfecht2025lossy}
Jeremy Vonderfecht and Feng Liu.
\newblock Lossy compression with pretrained diffusion models.
\newblock In \emph{ICLR}, 2025.

\bibitem[Wang et~al.(2003)Wang, Simoncelli, and Bovik]{wang2003multiscale}
Zhou Wang, Eero~P. Simoncelli, and Alan~C. Bovik.
\newblock Multiscale structural similarity for image quality assessment.
\newblock In \emph{Asilomar Conference on Signals, Systems and Computers},
  pages 1398--1402, 2003.

\bibitem[Xu et~al.(2024)Xu, Zhu, He, Li, Guo, Wang, Wang, Qin, Wang, Liu, and
  Zhang]{xu2024ipic}
Tongda Xu, Ziran Zhu, Dailan He, Yanghao Li, Lina Guo, Yuanyuan Wang, Zhe Wang,
  Hongwei Qin, Yan Wang, Jingjing Liu, and Ya-Qin Zhang.
\newblock Idempotence and perceptual image compression.
\newblock In \emph{ICLR}, 2024.

\bibitem[Xue et~al.(2025)Xue, Jia, Li, Li, Zhang, and Lu]{xue2025onedc}
Naifu Xue, Zhaoyang Jia, Jiahao Li, Bin Li, Yuan Zhang, and Yan Lu.
\newblock One-step diffusion-based image compression with semantic
  distillation.
\newblock In \emph{NeurIPS}, 2025.

\bibitem[Yang and Mandt(2023)]{yang2023conditional}
Ruihan Yang and Stephan Mandt.
\newblock Lossy image compression with conditional diffusion models.
\newblock In \emph{NeurIPS}, pages 64971--64995, 2023.

\bibitem[Zhang and Xu(2026)]{zhang2026tcddcm}
Fang Zhang and Linli Xu.
\newblock Trajectory-consistent denoising diffusion codebook models for
  zero-shot high-fidelity image compression at ultra-low bitrates.
\newblock In \emph{Proceedings of the Thirty-Fifth International Joint
  Conference on Artificial Intelligence}, pages 2064--2072, 2026.

\bibitem[Zhang et~al.(2018)Zhang, Isola, Efros, Shechtman, and
  Wang]{zhang2018unreasonable}
Richard Zhang, Phillip Isola, Alexei~A. Efros, Eli Shechtman, and Oliver Wang.
\newblock The unreasonable effectiveness of deep features as a perceptual
  metric.
\newblock In \emph{CVPR}, 2018.

\bibitem[Zhang et~al.(2025)Zhang, Luo, Li, and Liu]{zhang2025stablecodec}
Tianyu Zhang, Xin Luo, Li Li, and Dong Liu.
\newblock {StableCodec}: Taming one-step diffusion for extreme image
  compression.
\newblock In \emph{ICCV}, pages 17379--17389, 2025.

\end{thebibliography}
}

\clearpage
\appendix
\section*{Appendix}

\setcounter{equation}{0}
\setcounter{figure}{0}
\setcounter{table}{0}
\renewcommand{\theequation}{S\arabic{equation}}
\renewcommand{\thefigure}{S\arabic{figure}}
\renewcommand{\thetable}{S\arabic{table}}
\renewcommand{\theHequation}{appendix.\arabic{equation}}
\renewcommand{\theHfigure}{appendix.\arabic{figure}}
\renewcommand{\theHtable}{appendix.\arabic{table}}


\section{Experimental Settings}
\label{app:experiments}

We evaluate Foresight-DDCM on Kodak24~\cite{franzen1999kodak},
DIV2K~\cite{agustsson2017ntire}, and CLIC 2020~\cite{toderici2020clic}
using $512\times512$ RGB images. Kodak24 images are center-cropped
directly. For DIV2K and CLIC 2020, we first resize each image so that
its shorter side is 512 pixels and then extract a $512\times512$
center crop. We report PSNR in RGB space, MS-SSIM~\cite{wang2003multiscale},
LPIPS~\cite{zhang2018unreasonable}, and DISTS~\cite{ding2022dists}.
The latter three metrics are computed using PyIQA~\cite{chen2022pyiqa}.

\subsection{Configurations}
\label{app:configurations}

\paragraph{Zero-Shot Methods.}
All zero-shot methods use the pretrained Stable Diffusion 2.1 Base
checkpoint~\cite{rombach2022highresolution} with half-precision
(float16) inference. The denoising networks remain frozen. All baselines are evaluated
using the same prepared images. The remaining settings are as follows.

\begin{itemize}
    \raggedright
    \item \textbf{Foresight-DDCM (ours).}
    We use $T=30$, $K=16{,}384$, $C=1$, $n=10$, $q=2$, and $r=3$,
    with $M\in\{60,70,75,90,100,110,120,125\}$.
    We retain the sampling schedule and bitrate-dependent allocation
    of deterministic DDIM steps used by Turbo-DDCM~\cite{vaisman2026turbo}.

    \item \textbf{Turbo-DDCM~\cite{vaisman2026turbo}.}
    We use $T=30$, $K=16{,}384$, $C=1$, and
    $M\in\{45,60,75,90,100,125\}$.
    The sampling schedule and the number of final deterministic DDIM
    steps follow the released implementation~\cite{vaisman2026turbo}.

    \item \textbf{DDCM~\cite{ohayon2025ddcm}.}
    We use $T\in\{500,1000\}$, $K\in\{64,128,\ldots,8192\}$,
    $M\in\{1,2,\ldots,6\}$, and $C\in\{2,3\}$, following the
    hyperparameter ranges reported by the authors~\cite{ohayon2025ddcm}.

    \item \textbf{DiffC~\cite{vonderfecht2025lossy}.}
    We use the CUDA implementation of
    DiffC~\cite{theis2022lossy,vonderfecht2025lossy} with the provided
    sampling schedules and $D_{\mathrm{KL}}$ settings.
    The reconstruction timesteps are set to $\{500,300,100,40,20\}$.
\end{itemize}

\paragraph{Trained Methods.}
We use the following pretrained checkpoints and inference settings.

\begin{itemize}
    \raggedright
    \item \textbf{DiffEIC~\cite{li2024diffeic}.}
    We use the \texttt{1\_2\_X} checkpoints for
    $X\in\{1,2,4,8,16\}$, with 50 denoising
    steps.

    \item \textbf{DiT-IC~\cite{shi2026ditic}.}
    We use the four merged EMA checkpoints,
    \texttt{q1\_merge\_ema.pt} through \texttt{q4\_merge\_ema.pt},
    with the provided one-step inference settings.

    \item \textbf{MS-ILLM~\cite{muckley2023illm}.}
    We use the \texttt{msillm\_target\_Xbpp.ckpt} checkpoints for
    $X\in\{0.00218,0.00438,0.035,0.07,0.14\}$.
    The first four checkpoints are evaluated on Kodak24 and DIV2K,
    and all five are evaluated on CLIC 2020.

    \item \textbf{StableCodec~\cite{zhang2025stablecodec}.}
    We use the \texttt{stablecodec\_ftX.pkl} checkpoints for
    $X\in\{2,4,8,16,32\}$, with the released one-step inference
    settings.

    \item \textbf{RDEIC~\cite{li2025rdeic}.}
    We evaluate RDEIC using the
    \texttt{rdeic\_X\_step5.ckpt} checkpoints for
    $X\in\{0.1,0.25,0.5,1,2\}$, with five denoising
    steps.
\end{itemize}

\paragraph{SD 2.1 VAE Reconstruction Reference.}
We obtain this reference by passing each input image through the
SD 2.1 Base VAE encoder and decoder without compression.
The latent representation is obtained from the mode of the VAE
posterior, with both networks evaluated in
float16~\cite{rombach2022highresolution}.
This reference measures reconstruction through the pretrained VAE;
it is not a mathematical upper bound on reconstruction quality.

\subsection{Sampling Schedule and Bitstream}
\label{app:schedule_bitstream}

\paragraph{Sampling Schedule.}
For Foresight-DDCM and Turbo-DDCM, the 30 diffusion timesteps,
listed in denoising order, are
\begin{equation}
\begin{split}
(&999,834,704,591,520,455,410,353,313,269,\\
 &231,204,175,156,135,118,101,90,76,66,\\
 &54,45,40,34,29,23,18,12,7,1).
\end{split}
\label{eq:app_schedule}
\end{equation}
The final transition uses the scheduler entry at timestep zero.
The coefficients in Eq.~\eqref{eq:prelim_ab} are evaluated for
each scheduled transition using the corresponding cumulative
noise coefficients. Thus, adjacent steps in the derivation refer
to adjacent entries of the sampling schedule.
Table~\ref{tab:app_rate_schedule} gives the number of steps with
codebook noise and the deterministic DDIM steps at each operating
point. The final $r=3$ steps with codebook noise use RGB-FB;
the preceding codebook steps use FSL and FCGT.
The deterministic DDIM steps transmit no atom information.

\begin{table}[t]
\centering
\small
\setlength{\tabcolsep}{5pt}
\caption{Sampling allocation for $T=30$, $K=16{,}384$, and $C=1$.
Bitrate includes byte padding.}
\label{tab:app_rate_schedule}
\begin{tabular}{@{}rrrr@{}}
\toprule
$M$ & Codebook steps & DDIM steps & bpp\\
\midrule
45  & 4  & 26 & 0.00748\\
60  & 10 & 20 & 0.02396\\
70  & 13 & 17 & 0.03561\\
75  & 15 & 15 & 0.04361\\
90  & 19 & 11 & 0.06461\\
100 & 21 & 9  & 0.07813\\
110 & 23 & 7  & 0.09283\\
120 & 25 & 5  & 0.10864\\
125 & 26 & 4  & 0.11703\\
\bottomrule
\end{tabular}
\end{table}

\paragraph{Shared Randomness.}
The default seed is $88{,}888{,}888$. The initial Gaussian latent
and each codebook are generated separately with PyTorch CUDA
generators. The initial latent has shape $1\times4\times64\times64$.
For codebook step $j$ in denoising order, the codebook generator
uses the default seed plus $j$. Gaussian atoms are generated in
float16. The encoder and decoder use the same model, schedule,
seed, tensor shapes, and random-number generation implementation.
The paired-seed experiment is described in
Appendix~\ref{app:complexity}.

\paragraph{Bitstream Representation.}
For one-bit coefficients, the selected atom indices are sorted
and represented by the lexicographic rank of their unordered
combination. The associated signs are stored in the same order.
Each codebook step uses
\begin{equation}
 b_{\mathrm{step}}=
 \left\lceil\log_2\binom{K}{M}\right\rceil+M
\label{eq:app_bits_per_step}
\end{equation}
bits. The stepwise representations are concatenated and padded
to a byte boundary for storage. If $N_{\mathrm{cb}}$ denotes the
number of codebook steps, the payload and serialized rates are
\begin{equation}
\begin{aligned}
 R_{\mathrm{payload}}&=\frac{N_{\mathrm{cb}}b_{\mathrm{step}}}{HW},\\
 R_{\mathrm{file}}&=\frac{8\left\lceil
 N_{\mathrm{cb}}b_{\mathrm{step}}/8\right\rceil}{HW},
\end{aligned}
\label{eq:app_rates}
\end{equation}
where $H$ and $W$ are the image dimensions.
At $M=100$, the payload contains 20,475 bits and occupies
2,560 bytes after padding. The rates are 0.078106 and
0.078125 bpp, respectively; both round to 0.0781 bpp.
Shared model parameters, the sampling schedule, the seed, and
the codec configuration are supplied to the decoder separately
and are not included in these rates. FSL gradients, RGB gradients,
and rejected combinations are not transmitted.

\paragraph{Runtime.}
The updated runtime comparison is reported in
Table~\ref{tab:complexity} of the main paper and was measured
on an NVIDIA RTX PRO 6000. The separate FCGT experiment also uses an RTX PRO 6000, with
the timing scope specified in Appendix~\ref{app:complexity}.
The decoder follows the same sampling and codebook reconstruction
procedure as Turbo-DDCM; this establishes the same decoding
operations, rather than identical measured wall-clock times.

\section{Gradient Derivations and Multi-Step Extension}
\label{app:derivations}

\subsection{FCGT for Two-Step Lookahead}
\label{app:fcgt}

\paragraph{Backpropagation Through Future Denoising.}
We use the candidate noise $\bm z_t^{\prime}=\mathcal N(\bm w_t)$ and the
reverse update $\widehat{\bm x}_{t-1}(\bm z_t^{\prime})$ defined in the
main paper. The Jacobian of the denoiser at timestep $t-1$,
evaluated at this updated latent, is
\begin{equation}
    \bm J_{t-1}
    =
    \left.
    \frac{\partial f_\theta(\bm x,t-1)}{\partial\bm x}
    \right|_{\bm x=\widehat{\bm x}_{t-1}(\bm z_t^{\prime})}
    \in\mathbb R^{d\times d},
\label{eq:app_future_jacobian}
\end{equation}
where $d$ is the number of latent elements.
With $\bm x_t$ and $\widehat{\bm x}_{0|t}$ held fixed,
differentiating the two-step error in
Eq.~\eqref{eq:method_two_step_error} gives
\begin{equation}
    \frac{\partial\bm\Delta_2}{\partial\bm z_t^{\prime}}
    =
    -\sigma_t\bigl(A_{t-1}\bm J_{t-1}
    +B_{t-1}\bm I\bigr),
\label{eq:app_delta_jacobian}
\end{equation}
where $\bm I$ is the $d$-dimensional identity matrix.
For the squared-error loss
$\mathcal L_{\mathrm{FSL}}=\|\bm\Delta_2\|_2^2$
defined in the main paper, the gradient with respect to the noise is
\begin{equation}
    \nabla_{\bm z_t^{\prime}}\mathcal L_{\mathrm{FSL}}
    =
    -2\sigma_t
    \bigl(A_{t-1}\bm J_{t-1}^{\mathsf T}
    +B_{t-1}\bm I\bigr)\bm\Delta_2.
\label{eq:app_v_gradient}
\end{equation}
The term containing $\bm J_{t-1}$ accounts for the effect of the
current noise on the next denoising prediction. The identity term
arises from the propagation of the current residual-fitting
error through the state transition. We compute
$\bm J_{t-1}^{\mathsf T}\bm\Delta_2$ using a
vector--Jacobian product (VJP) and continue backpropagation through
the noise normalization~\cite{baydin2018automatic}.

\paragraph{Backpropagation Through Noise Normalization.}
Let $\bar w_t$ and $\nu_t$ denote the mean and sample standard
deviation of the entries of $\bm w_t$:
\begin{equation}
    \bar w_t=\frac{1}{d}\sum_{i=1}^d w_{t,i},
    \qquad
    \nu_t^2=\frac{1}{d-1}
    \sum_{i=1}^d(w_{t,i}-\bar w_t)^2.
\label{eq:app_std_normalization}
\end{equation}
For $\mathcal N(\bm w_t)=\bm w_t/\nu_t$, the Jacobian is
\begin{equation}
    \frac{\partial\mathcal N(\bm w_t)}{\partial\bm w_t}
    =
    \frac{\bm I}{\nu_t}
    -
    \frac{\bm w_t(\bm w_t-\bar w_t\bm 1)^{\mathsf T}}
    {(d-1)\nu_t^3},
\label{eq:app_norm_jacobian}
\end{equation}
where $\bm 1$ is the $d$-dimensional all-ones vector.
Applying the chain rule to Eq.~\eqref{eq:app_v_gradient} gives
\begin{equation}
    \bm g_t^{\mathrm{FSL}}
    =
    -
    \left(
    \frac{\partial\mathcal N(\bm w_t)}
    {\partial\bm w_t}
    \right)^{\mathsf T}
    \nabla_{\bm z_t^{\prime}}\mathcal L_{\mathrm{FSL}}.
\label{eq:app_w_gradient}
\end{equation}
This negative gradient gives a descent direction for the FSL loss with respect to the current
noise combination, accounting for future denoising, the reverse
transition, and noise normalization.

\paragraph{From Continuous Gradients to Atom Scores.}
For a change $\delta\bm w_t$ in the atom combination,
a first-order approximation gives
\begin{equation}
\begin{aligned}
    \delta\mathcal L_{\mathrm{FSL}}
    &\approx
    -\left\langle\bm g_t^{\mathrm{FSL}},
    \delta\bm w_t\right\rangle,\\
    q_{t,k}&=\left\langle\bm c_t^{(k)},
    \bm g_t^{\mathrm{FSL}}\right\rangle.
\end{aligned}
\label{eq:app_atom_score}
\end{equation}
An added atom can take a coefficient of either $-1$ or $+1$.
Its largest predicted decrease in the loss is therefore $|q_{t,k}|$,
obtained with the coefficient $\operatorname{sign}(q_{t,k})$.
For an atom already in the combination, the corresponding signed
contribution is $(\bm s_t)_kq_{t,k}$.
These scores identify atoms to add and remove.
Each proposed combination is evaluated using
$\mathcal L_{\mathrm{FSL}}$ and accepted only if it strictly
lowers the loss. On acceptance, the coefficient vector, updated
latent, and current loss are replaced by those of the accepted
combination before the next round. Otherwise, they are retained.
This check guarantees a decrease only in the FSL loss for each
accepted replacement, not in the final RGB reconstruction error.

The search starts from the top-$M$ combination selected by correlation
with the current residual. In the first round, we remove the $n$
selected atoms with the lowest absolute residual correlations.
In subsequent rounds, we remove those with the lowest signed
contributions $(\bm s_t)_kq_{t,k}$.
The combination is then refilled with the $n$ atoms having the largest
$|q_{t,k}|$ among those outside the retained set.
Atoms removed in the same round can be selected again.
FCGT scores are recomputed for the current combination in each round,
with at most $q$ search rounds per denoising step.
The first-round residual criterion is an initialization-specific
implementation detail; subsequent removals use the signed FCGT
scores. A rejected first-round proposal does not prevent the
second round. Proposals with unchanged support or nonpositive
predicted improvement can be skipped in the main implementation.
The controlled screening experiment evaluates proposals without
this early rejection, as described in Appendix~\ref{app:complexity}.
The implementation evaluates mean squared error rather than the
squared norm. The constant factor $1/d$ leaves candidate rankings,
gradient-score rankings, and strict loss comparisons unchanged.

\subsection{RGB Reconstruction Feedback}
\label{app:rgb}

RGB-FB backpropagates the RGB reconstruction loss to the current
clean-latent prediction $\widehat{\bm x}_{0|t}$.
Let
\[
    \bm J_D
    =
    \left.
    \frac{\partial D(\bm x)}{\partial\bm x}
    \right|_{\bm x=\widehat{\bm x}_{0|t}}
    \in\mathbb R^{m\times d}
\]
denote the Jacobian of the VAE decoder, where $m$ is the number
of RGB image elements. Differentiating the squared RGB reconstruction
error defined in the main paper gives
\begin{equation}
    \bm g_t^{\mathrm{RGB}}
    =
    2\bm J_D^{\mathsf T}
    \left(\bm y-D(\widehat{\bm x}_{0|t})\right).
\label{eq:app_rgb_direction}
\end{equation}
This VJP converts the image-domain reconstruction error into a
descent direction in latent space. The clean-latent prediction
is treated as the input to the decoder for this gradient computation.
The current candidate noise has not yet entered this prediction.
The RGB gradient therefore supplies an image-domain direction for
atom selection; it is not the derivative of the final decoded
image with respect to a discrete atom index.

Before combining the RGB direction with the current residual,
we normalize both using
\begin{equation}
    \mathcal N_\varepsilon(\bm a)
    =
    \frac{\bm a}
    {\max\{\operatorname{std}(\bm a),\varepsilon\}},
    \qquad \varepsilon=10^{-6}.
\label{eq:app_stable_normalization}
\end{equation}
In the final $r$ denoising steps that involve codebook atom selection,
the fused direction is
\begin{equation}
    \widetilde{\bm r}_t
    =
    \mathcal N_\varepsilon(\bm r_t)
    +
    \mathcal N_\varepsilon(\bm g_t^{\mathrm{RGB}}).
\label{eq:app_rgb_fusion}
\end{equation}
The implementation normalizes the fused direction once more before
computing atom scores. This positive rescaling preserves their
ranking and signs.
The VAE decoder runs in half precision, while the loss and direction
fusion are computed in single precision.
We scale the loss by $32{,}768$ before backpropagation to
reduce gradient underflow in half precision.
When the standard deviation exceeds the stability threshold,
direction normalization removes this constant scaling.

\subsection{Multi-Step Lookahead}
\label{app:multistep}

We extend FSL to $L$ steps by continuing denoising from the current
atom combination. Codebook noise is added in the first $L-1$
transitions, and the loss is computed from the posterior mean
of the final transition.
The reference trajectory starts from the current $\bm x_t$ and
recursively follows the posterior mean with each clean-latent
prediction replaced by the target $\bm x_0$.
Let $j$ index the steps from the current timestep, and let
$\bm E_j$ denote the difference between the reference and generated
latents, with $\bm E_0=\bm 0$.
Writing the prediction residual along the generated trajectory as
$\bm r_{t-j}$ gives
\begin{equation}
    \bm E_{j+1}
    =
    A_{t-j}\bm r_{t-j}
    +B_{t-j}\bm E_j
    -\sigma_{t-j}\bm z_{t-j},
\label{eq:app_multistep_error}
\end{equation}
for $j=0,\ldots,L-2$.
The posterior mean error at the final transition and the resulting
lookahead loss are
\begin{equation}
\begin{aligned}
    \bm\Delta_L
    &=
    A_{t-L+1}\bm r_{t-L+1}
    +B_{t-L+1}\bm E_{L-1},\\
    \mathcal L_L
    &=\|\bm\Delta_L\|_2^2.
\end{aligned}
\label{eq:app_multistep_objective}
\end{equation}
For $L=2$, $\bm E_1=A_t\bm r_t-\sigma_t\bm z_t^{\prime}$,
and Eq.~\eqref{eq:app_multistep_objective} recovers the FSL loss
used in the main paper.

The extension optimizes the current atom combination.
At intermediate steps, atom combinations are selected using the
corresponding prediction residuals.
During backpropagation, their discrete indices and signs are held
fixed, and the gradient is propagated through the future denoisers
and state transitions to the current noise combination.
When a new current combination is evaluated, the future latents
and intermediate atom selections are recomputed.
Each additional lookahead step requires another denoiser evaluation
and its associated gradient computation.
The main method uses $L=2$, requiring one additional denoiser
evaluation to capture the next-step prediction error and the
propagation of the current residual-fitting error.
All reported Foresight-DDCM experiments use this two-step
configuration. The multi-step formulation is an extension of the
derivation and is not evaluated in the reported experiments.

\section{Additional Evaluations}
\label{app:additional_evaluations}

\subsection{Candidate-Selection Diagnostic}
\label{app:motivation_protocol}

The motivation experiment in Fig.~\ref{fig:motivation_psnr_steps}
of the main paper compares two selection criteria at the same
encoding state. The 24 Kodak images use the preprocessing in
Appendix~\ref{app:experiments}. Turbo-DDCM uses
$T=30$, $K=16{,}384$, $M=100$, and $C=1$; DDCM uses
$T=1000$, $K=128$, $M=2$, and $C=3$.
We inspect steps $\{5,8,11,14,17,20\}$ for Turbo-DDCM and
$\{201,350,500,650,799,949\}$ for DDCM.
These are one-based positions in denoising order, not the
decreasing diffusion timesteps supplied to the denoiser.

At each inspected state, a fixed local set of 16 candidates
contains the original choice and 15 alternatives generated before
final reconstruction errors are measured. Turbo-DDCM alternatives
replace one, two, or four atoms near the residual-selection
boundary; DDCM alternatives vary atom indices and quantized
coefficients while preserving the coding configuration.
All candidates share the same latent at the inspected step.
After substituting a candidate, we rerun the subsequent denoisers
using the same remaining noise sequence recorded from the baseline.
Only the choice at the inspected step changes.

The current fitting criterion is
$\|A_t\bm r_t-\sigma_t\bm z_t^{\prime}\|_2^2$;
the final criterion is RGB reconstruction squared error after
completing denoising. The plotted values are the mean final PSNR
of the candidates selected by these two criteria. Curves
interpolate the six measured points for each method.
The minimum-current-error choice in this diagnostic is not
necessarily the original baseline choice, which is based on
residual correlation. Likewise, the best final reconstruction
is the best within the tested local set, not a global optimum
over all codebook combinations.

The gap shows that improving immediate fitting error need not
improve final reconstruction under a fixed continuation.
The smaller gap at later steps is an observation from this diagnostic; it does not independently establish the effect of FSL or the best point at which to switch to RGB-FB. Those components and their step
allocation are evaluated separately in the main paper.

\subsection{Residual Scores and Reconstruction Quality}
\label{app:score_quality}

We compare the cumulative residual scores and final reconstruction
quality of Turbo-DDCM and Foresight-DDCM on Kodak24, DIV2K, and
CLIC 2020. Both methods use $T=30$, $K=16{,}384$, and $M=100$,
with the same codebook seed.
Let $\mathcal I_{\mathrm{cb}}$ denote the set of timesteps at which
codebook noise is used. The cumulative residual score for image $i$
and its dataset average are defined as
\begin{equation}
\begin{aligned}
    R^{(i)}
    &=
    \sum_{t\in\mathcal I_{\mathrm{cb}}}
    \sum_{k\in\mathcal S_t^{(i)}}
    (\bm s_t^{(i)})_k
    \left\langle\bm c_t^{(k)},\bm r_t^{(i)}\right\rangle,\\
    \overline R
    &=\frac{1}{N_{\mathrm{img}}}\sum_{i=1}^{N_{\mathrm{img}}}R^{(i)},
\end{aligned}
\label{eq:app_residual_score}
\end{equation}
where $N_{\mathrm{img}}$ is the number of images in the dataset.
For image $i$ at timestep $t$, $\mathcal S_t^{(i)}$ contains the
transmitted atom indices, $\bm s_t^{(i)}$ contains their coefficients,
and $\bm r_t^{(i)}$ is the current latent-space residual before
RGB feedback is applied.
The dataset average $\overline R$ measures the accumulated signed
correlations between the selected atoms and residuals along the
encoding trajectory.

\begin{figure}
    \centering
    \begin{subfigure}[t]{\linewidth}
        \centering
        \includegraphics[width=0.8\linewidth]{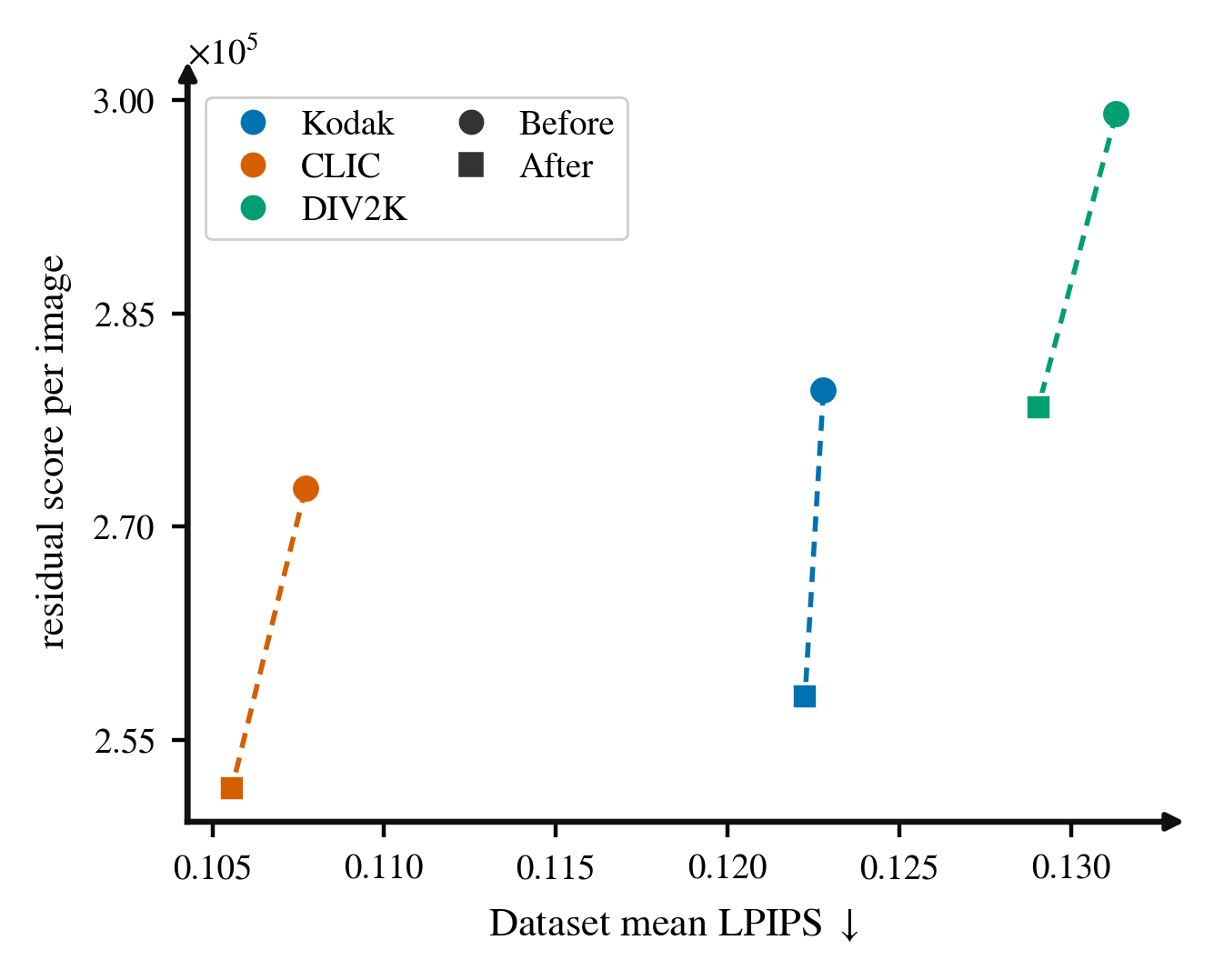}
        \caption{Cumulative residual score versus LPIPS.}
        \label{fig:score_vs_lpips}
    \end{subfigure}

    \vspace{0pt}

    \begin{subfigure}[t]{\linewidth}
        \centering
        \includegraphics[width=0.8\linewidth]{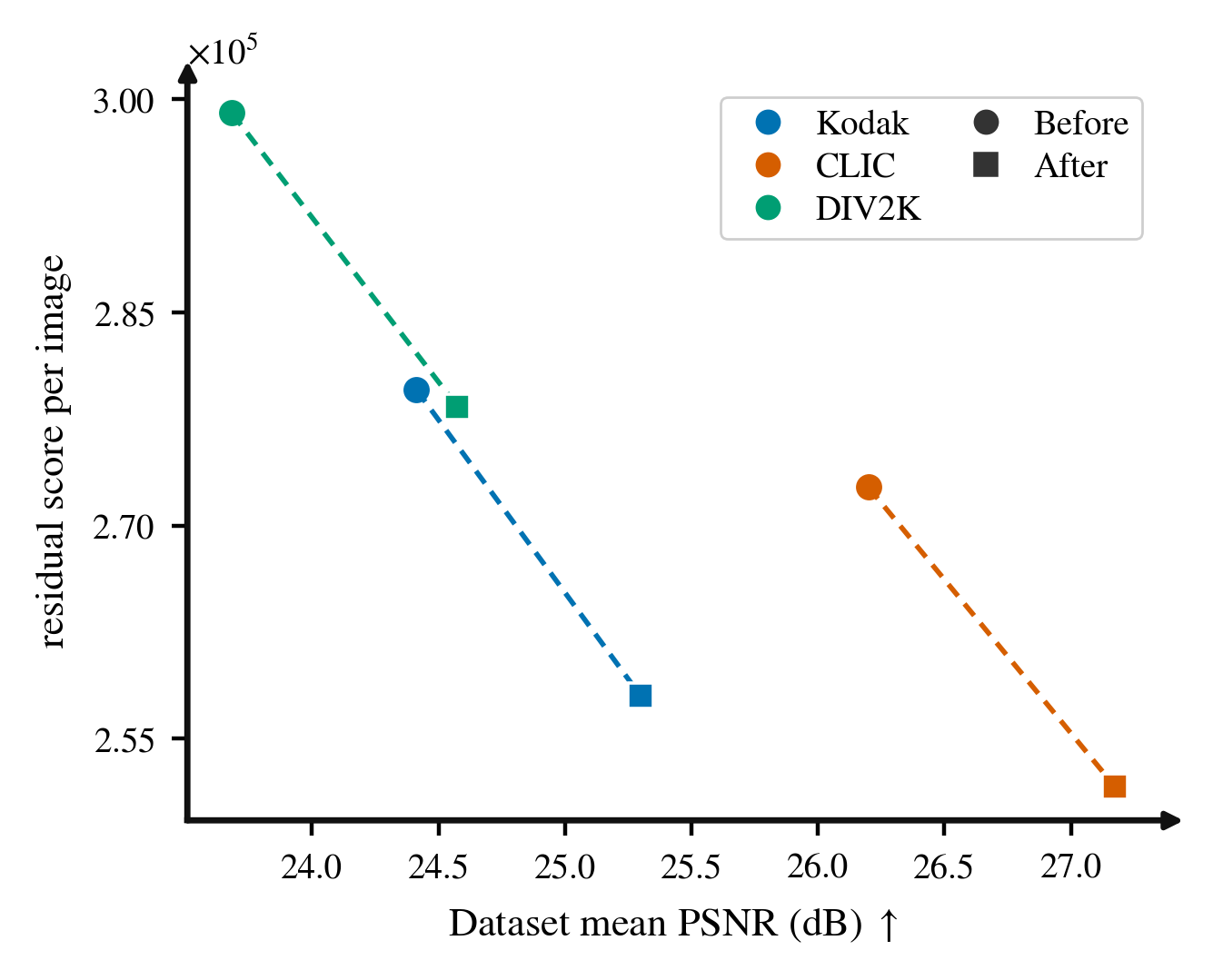}
        \caption{Cumulative residual score versus PSNR.}
        \label{fig:score_vs_psnr}
    \end{subfigure}

    \caption{Cumulative residual scores and reconstruction quality.
    Circles and squares represent Turbo-DDCM and Foresight-DDCM,
    respectively. Each point is a dataset average, and dashed lines
    connect results on the same dataset.}
    \label{fig:score_quality}
\end{figure}

As shown in Fig.~\ref{fig:score_quality}, Foresight-DDCM achieves
higher PSNR and lower LPIPS on all three datasets despite having
lower cumulative residual scores.
Thus, accumulated correlation with the current residual alone does
not fully characterize final reconstruction quality.
The two methods follow different trajectories, so their residuals
also differ. This comparison describes the complete encoders;
it does not isolate the effect of a selection criterion at a
shared latent. The diagnostic in
Appendix~\ref{app:motivation_protocol} fixes the encoding state
and remaining noise sequence for that comparison.

\subsection{FCGT Screening Protocol}
\label{app:complexity}

Table~\ref{tab:fcgt_ablation} of the main paper reports the
screening ablation. All three variants use the 24 Kodak images,
SD 2.1 Base in float16, $T=30$, $K=16{,}384$, $M=100$,
$C=1$, $n=10$, $q=2$, and $r=3$. The seeds are
$88{,}888{,}888$, $88{,}888{,}889$, and $88{,}888{,}890$.
Each seed is evaluated on all images. A seed is shared across
variants for initial noise and codebook generation, and proposal
sampling uses a separate random-number generator.
The results in the main paper are means over the three
dataset-level seed results.

Each encoding run has 21 codebook steps: 18 use two rounds of
lookahead search and the final three use the same RGB-FB rule.
At each lookahead step, the initial top-$M$ combination is
evaluated once. Its loss, or that of the latest accepted
combination, is reused as the parent loss in subsequent rounds.
All variants accept a proposal only if its actual FSL loss is
strictly smaller; a rejected proposal leaves the parent unchanged.

\paragraph{Random Screening.}
Each round removes $n$ uniformly sampled selected atoms and
inserts $n$ atoms sampled uniformly from outside the original
combination. Inserted coefficients take the signs of their
residual correlations. One proposal is evaluated per round.

\paragraph{FCGT Screening.}
Each round recomputes the VJP and constructs one proposal using
the rules in Appendix~\ref{app:fcgt}. In this ablation, every
round evaluates its proposal even if the support is unchanged
or the first-order predicted improvement is nonpositive.
Acceptance is determined by the actual FSL loss. This gives
random screening and FCGT screening the same number of proposal
evaluations, although FCGT also incurs the VJP computation.

\paragraph{Direct Candidate Evaluation.}
Each round evaluates the FCGT proposal together with 63 distinct
local alternatives. Each alternative removes ten atoms sampled
from the 20 selected atoms with the lowest absolute residual
correlations and inserts ten sampled from the 256 highest-ranked
atoms outside the current combination. Inserted signs follow
the residual correlations. The candidate with the lowest FSL
loss is accepted if it improves on the parent; duplicate
combinations reuse their existing loss values.
This is a specified local search that includes an FCGT proposal,
not exhaustive enumeration of all atom combinations.

\paragraph{Comparison Scope.}
FCGT uses one gradient to score all codebook atoms and limits
the number of proposals requiring future denoiser evaluation.
Direct evaluation searches a larger local set and also computes
the FCGT proposal. The comparison therefore measures the quality
and encoding cost of these search procedures, rather than
quality under an equal wall-clock budget. The near-matching
quality reported in the main paper applies to this operating
point and tested candidate construction.

\paragraph{Timing and Reconstruction Checks.}
Encoding is timed on a single NVIDIA RTX RPO 6000 with CUDA
synchronization before and after each measurement. The interval
starts with VAE encoding of the input image and ends after
serialization of the compression bitstream. It excludes model
loading, disk I/O, decoding, metric computation, and logging.
Each seed--method pair is warmed up with one full encoding run,
and the method order is rotated across seeds. Saved bitstreams
are decoded independently, and the decoded latent is checked
against the encoder's recorded latent before image metrics are
computed. The loss gradients affect only the encoder.

\subsection{Transfer to DiffC}
\label{app:diffc_transfer}

\begin{table}
    \small
    \setlength{\tabcolsep}{4pt}
    \renewcommand{\arraystretch}{1.2}
    \vspace{0pt}
    \centering
    \caption{DiffC transfer results (BD-rate $\downarrow$~\cite{bjontegaard2001bd}).}
    \label{tab:diffc_transfer}
    \begin{tabular}{lcccc}
        \toprule
        Model Variants   & PSNR      & MS-SSIM  & LPIPS    & DISTS    \\
        \midrule
        \midrule
        DiffC~\cite{vonderfecht2025lossy}  & 0    & 0   & 0   & 0     \\
        + FSL            & -3.42\%   & -1.30\%  & 1.94\%   & 5.39\%   \\
        + RGB-FB         & -12.98\%  & -6.75\%  & -1.37\%  & -4.37\%  \\
        + FSL \& RGB-FB  & -14.40\%  & -5.84\%  & 1.45\%   & 3.26\%   \\
        \bottomrule
    \end{tabular}
\end{table}

We adapt FSL and RGB-FB to DiffC's reverse channel coding framework.
Table~\ref{tab:fanyong} in the main paper reports the results
of their joint application, while Table~\ref{tab:diffc_transfer}
provides a full comparison of the individual components
and their combination.
The four variants share SD 2.1 Base, float16 inference, an empty
prompt, no classifier-free guidance, and the same encoding
schedule and prescribed per-step $D_{\mathrm{KL}}$ values.
The reconstruction checkpoints are $\{500,300,100,40,20\}$.
For each checkpoint, encoding ends at the first scheduled
timestep at or below it, followed by the standard DiffC denoising
procedure. The experiment seed is 231 and the initial channel
seed is zero.

With FSL, the channel coder provides four candidate samples
with their transmissible indices. Each sample produces an
updated latent, which is denoised once to compute the next
reverse mean. The encoder compares this mean with the target
posterior mean two scheduled transitions ahead and selects the
candidate with the smallest squared error. The selected channel
indices are passed to the unchanged DiffC decoder. This transfers
the lookahead selection criterion; it does not use FCGT's
discrete atom-replacement procedure.

With RGB-FB, a decoder gradient is computed from the current
clean-latent prediction during the final three coding steps
before the reconstruction checkpoint. The normalized gradient
is added to the normalized Gaussian channel mean with unit
weight. The fused vector is rescaled to preserve the original
channel-mean norm before channel coding. In the combined variant,
this feedback guides candidate generation during those steps,
and FSL selects among the candidates whenever a subsequent
scheduled transition is available. The final transition uses
RGB feedback without lookahead.

All variants use the same bitstream decoder. The serialized
DiffC stream includes a 12-byte header containing the image
dimensions and reconstruction configuration; the shared model
and channel-coding configuration are excluded. The reported
BD-rate changes describe each metric separately: the combined
guidance gives the largest PSNR reduction, while RGB-FB alone
improves all four metrics. Transfer therefore supports the
applicability of the guidance, without implying simultaneous
improvements in every metric for every variant.

\subsection{Additional Rate--Distortion--Perception Results}
\label{app:additional_results}

Tables~\ref{tab:kodak24}--\ref{tab:clic2020} provide the
individual operating points for the three datasets.
At the common 0.0240 bpp point, Foresight-DDCM improves PSNR
and MS-SSIM over Turbo-DDCM on all three datasets, while LPIPS
and DISTS increase. Thus, the fidelity gains at this bitrate
come with a perceptual-distortion tradeoff. Comparisons at
higher bitrates should likewise be made separately for each
metric over the overlapping rate range.
The 0.017 bpp point in the RGB-step ablation is an additional
operating point and is not part of these full-comparison tables.
The current tables therefore do not establish the default
method's tradeoff below 0.0240 bpp.

\section{Encoding Procedure}
\label{app:Pseudocode}

Algorithm~\ref{tab:encoding_pseudocode} uses the sampling schedule
and codebook-step allocation in Appendix~\ref{app:schedule_bitstream}.
Let $\mathcal I_{\mathrm{cb}}$ be the codebook steps and
$\mathcal I_{\mathrm{RGB}}$ its final $r$ entries in denoising order.
This assigns exactly $r$ codebook steps to RGB-FB and excludes
the deterministic DDIM steps.

The operator $\operatorname{TopM}(\bm C,\bm a)$ selects the atoms with the largest absolute inner products with a and assigns their corresponding signs. The replacement operator follows
Appendix~\ref{app:fcgt}: the first round removes atoms by
absolute residual correlation, and later rounds use signed FCGT
scores. Insertion excludes only the retained atoms, so removed
atoms may re-enter. Unchanged support or no predicted gain
yields a null proposal.

\renewcommand{\thealgocf}{S\arabic{algocf}}
\begin{algorithm}[t]
\small
\SetAlgoNoLine
\caption{Foresight-DDCM Encoding}
\label{tab:encoding_pseudocode}
\Input{Image $\bm y$; shared schedule, seed, and codebooks;
parameters $M,n,q,r$}
\Output{Bitstream $\mathcal B$}
$\bm x_0\leftarrow\mathcal E(\bm y)$;
$\bm x_T\leftarrow$ shared initial Gaussian noise\;
$\mathcal B\leftarrow\varnothing$\;
Determine $\mathcal I_{\mathrm{cb}}$ and its final $r$ entries
$\mathcal I_{\mathrm{RGB}}$\;
\For{each scheduled step $t$ in denoising order}{
 $\widehat{\bm x}_{0|t}\leftarrow f_\theta(\bm x_t,t)$\;
 $\bm r_t\leftarrow\bm x_0-\widehat{\bm x}_{0|t}$\;
 \eIf{$t\in\mathcal I_{\mathrm{cb}}$}{
  Regenerate $\bm C_t$ from the shared step seed\;
  \eIf{$t\in\mathcal I_{\mathrm{RGB}}$}{
   $\bm g_t^{\mathrm{RGB}}\leftarrow
   -\nabla_{\widehat{\bm x}_{0|t}}\mathcal L_{\mathrm{RGB}}$\;
   $\widetilde{\bm r}_t\leftarrow
   \mathcal N_\varepsilon(\bm r_t)+
   \mathcal N_\varepsilon(\bm g_t^{\mathrm{RGB}})$\;
   $\bm s_t^*\leftarrow\operatorname{TopM}
     (\bm C_t,\widetilde{\bm r}_t)$\;
  }{
   $\bm s_t\leftarrow\operatorname{TopM}(\bm C_t,\bm r_t)$\;
   $\ell\leftarrow\mathcal L_{\mathrm{FSL}}(\mathcal N(\bm C_t\bm s_t))$\;
   \For{$j=1,\ldots,q$}{
    $\bm w_t\leftarrow\bm C_t\bm s_t$\;
    $\bm g_t^{\mathrm{FSL}}\leftarrow-\nabla_{\bm w_t}
      \mathcal L_{\mathrm{FSL}}(\mathcal N(\bm w_t))$\;
    $q_{t,k}\leftarrow\langle\bm c_t^{(k)},\bm g_t^{\mathrm{FSL}}\rangle$
      for all $k$\;
    $\bm s_t^{\mathrm{prop}}\leftarrow
      \operatorname{Replace}_n(\bm s_t,\bm r_t,\{q_{t,k}\},j)$\;
    \If{proposal is null}{
      Continue if $j=1$ and $q\geq2$; otherwise stop\;
    }
    $\ell_{\mathrm{prop}}\leftarrow\mathcal L_{\mathrm{FSL}}
      (\mathcal N(\bm C_t\bm s_t^{\mathrm{prop}}))$\;
    \eIf{$\ell_{\mathrm{prop}}<\ell$}{
      $\bm s_t\leftarrow\bm s_t^{\mathrm{prop}}$;
      $\ell\leftarrow\ell_{\mathrm{prop}}$\;
    }{
      Retain $\bm s_t$ and $\ell$; stop if $j\geq2$\;
    }
   }
   $\bm s_t^*\leftarrow\bm s_t$\;
  }
  $\bm z_t^*\leftarrow\mathcal N(\bm C_t\bm s_t^*)$\;
  $\bm x_{t-1}\leftarrow A_t\widehat{\bm x}_{0|t}
    +B_t\bm x_t+\sigma_t\bm z_t^*$\;
  Append the indices and signs in $\bm s_t^*$ to $\mathcal B$\;
 }{
  $\bm x_{t-1}\leftarrow$ deterministic DDIM update\;
 }
 Continue with the updated latent $\bm x_{t-1}$\;
}
Serialize $\mathcal B$ and pad it to a byte boundary\;
\Return{$\mathcal B$}\;
\end{algorithm}

Each accepted proposal updates the combination used in the next
round. Only the final indices and signs are transmitted, and
denoising continues from the corresponding reverse update.

\clearpage
\begin{figure*}
    \centering
    \includegraphics[width=0.9\linewidth,height=0.88\textheight,keepaspectratio]{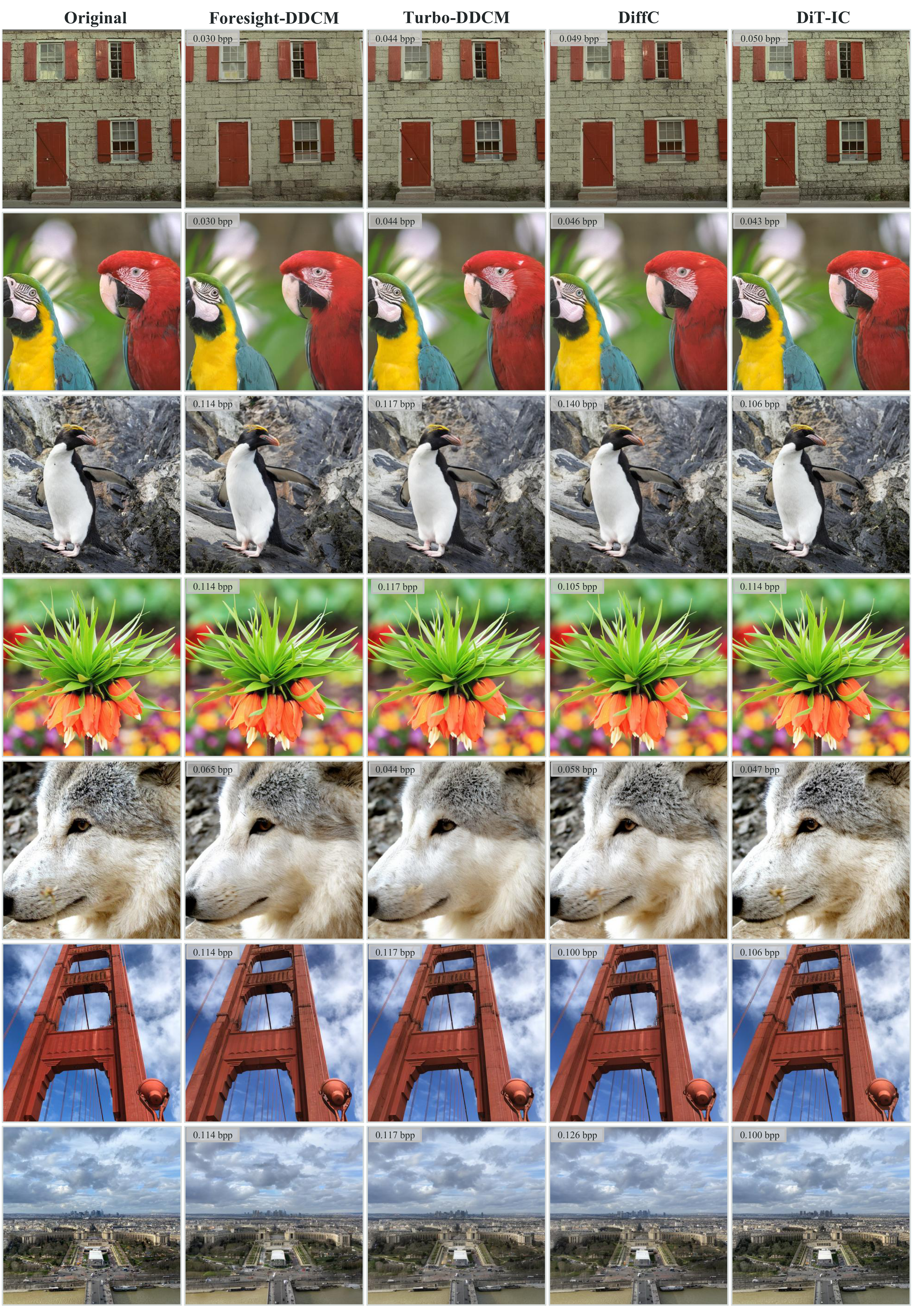}
    \caption{Qualitative comparisons on Kodak24, DIV2K, and CLIC 2020
    at $512\times512$ resolution. Images are preprocessed as described
    in Appendix~\ref{app:experiments}. The examples illustrate the reconstruction fidelity and
    perceptual differences among the compared methods.}
    \label{fig:qualitative_comparison_app}
\end{figure*}

\begin{table*}[t]
  \centering
  \caption{Quantitative comparison on the Kodak24 dataset.}
  \label{tab:kodak24}
  \small
  \setlength{\tabcolsep}{5pt}
  \begin{tabular}{@{}l B P M L D@{}}
    \toprule
    \textbf{Method} &
    \multicolumn{1}{c}{\textbf{bpp}} &
    \multicolumn{1}{c}{\textbf{PSNR (dB)}$\,\uparrow$} &
    \multicolumn{1}{c}{\textbf{MS-SSIM}$\,\uparrow$} &
    \multicolumn{1}{c}{\textbf{LPIPS}$\,\downarrow$} &
    \multicolumn{1}{c}{\textbf{DISTS}$\,\downarrow$}  \\
    \midrule
    \multirow{4}{*}{DDCM}
       & 0.0133  & 20.39  & 0.6527  & 0.3597  & 0.2008 \\
       & 0.0305  & 22.11  & 0.7624  & 0.2186  & 0.1227 \\
       & 0.0648  & 22.74  & 0.7974  & 0.1798  & 0.0988 \\
       & 0.1143  & 23.46  & 0.8343  & 0.1424  & 0.0805 \\
    \midrule
    \multirow{5}{*}{DiffC}
       & 0.0072  & 18.78  & 0.5844  & 0.3965  & 0.1938 \\
       & 0.0184  & 21.23  & 0.7283  & 0.2580  & 0.1345 \\
       & 0.0496  & 23.76  & 0.8450  & 0.1453  & 0.0857 \\
       & 0.0810  & 24.88  & 0.8828  & 0.1092  & 0.0687 \\
       & 0.1088  & 25.43  & 0.8993  & 0.0945  & 0.0611 \\
    \midrule
    \multirow{6}{*}{Turbo-DDCM}
       & 0.0075  & 18.83  & 0.5756  & 0.4247  & 0.2038 \\
       & 0.0240  & 21.72  & 0.7470  & 0.2377  & 0.1262 \\
       & 0.0436  & 23.12  & 0.8130  & 0.1693  & 0.0956 \\
       & 0.0646  & 24.00  & 0.8499  & 0.1364  & 0.0820 \\
       & 0.0781  & 24.43  & 0.8653  & 0.1223  & 0.0724 \\
       & 0.1170  & 25.17  & 0.8908  & 0.0993  & 0.0615 \\
    \midrule
    \multirow{8}{*}{\textbf{Foresight-DDCM}}
       & 0.0240  & 22.68  & 0.7677  & 0.2625  & 0.1495 \\
       & 0.0356  & 23.64  & 0.8114  & 0.2053  & 0.1181 \\
       & 0.0436  & 24.10  & 0.8308  & 0.1765  & 0.1054 \\
       & 0.0646  & 24.89  & 0.8621  & 0.1366  & 0.0823 \\
       & 0.0781  & 25.26  & 0.8750  & 0.1208  & 0.0751 \\
       & 0.0928  & 25.57  & 0.8866  & 0.1093  & 0.0673 \\
       & 0.1086  & 25.86  & 0.8950  & 0.1006  & 0.0639 \\
       & 0.1170  & 25.99  & 0.8986  & 0.0973  & 0.0616 \\
    \midrule
    \multirow{5}{*}{DiffEIC}
       & 0.0212  & 18.03  & 0.6110  & 0.3743  & 0.1763 \\
       & 0.0393  & 20.51  & 0.7328  & 0.2537  & 0.1350 \\
       & 0.0626  & 22.47  & 0.8089  & 0.1739  & 0.0998 \\
       & 0.0935  & 23.83  & 0.8610  & 0.1283  & 0.0783 \\
       & 0.1252  & 24.06  & 0.8888  & 0.1062  & 0.0688 \\
    \midrule
    \multirow{4}{*}{MS-ILLM}
       & 0.0050  & 20.27  & 0.6023  & 0.5030  & 0.3393 \\
       & 0.0084  & 21.43  & 0.6720  & 0.4028  & 0.2713 \\
       & 0.0447  & 24.48  & 0.8484  & 0.1601  & 0.1436 \\
       & 0.0817  & 25.71  & 0.8922  & 0.1101  & 0.1172 \\
    \midrule
    \multirow{3}{*}{PerCo (SD)}
       & 0.0047  & 15.90  & 0.4045  & 0.6095  & 0.3044 \\
       & 0.0342  & 18.93  & 0.6660  & 0.3193  & 0.1683 \\
       & 0.1279  & 22.58  & 0.8469  & 0.1425  & 0.0851 \\
    \midrule
    \multirow{5}{*}{StableCodec}
       & 0.0072  & 19.94  & 0.6337  & 0.3172  & 0.1685 \\
       & 0.0125  & 20.99  & 0.7075  & 0.2490  & 0.1337 \\
       & 0.0191  & 21.72  & 0.7524  & 0.2086  & 0.1162 \\
       & 0.0272  & 22.34  & 0.7843  & 0.1835  & 0.1064 \\
       & 0.0362  & 22.69  & 0.8043  & 0.1667  & 0.0986 \\
    \midrule
    \multirow{4}{*}{DiT-IC}
       & 0.0097  & 19.11  & 0.6147  & 0.2503  & 0.1528 \\
       & 0.0460  & 22.51  & 0.8152  & 0.1185  & 0.0810 \\
       & 0.0826  & 23.80  & 0.8621  & 0.0931  & 0.0628 \\
       & 0.1021  & 24.16  & 0.8711  & 0.0876  & 0.0571 \\
    \midrule
    \multirow{5}{*}{RDEIC}
       & 0.0250  & 21.96  & 0.7589  & 0.2031  & 0.1535 \\
       & 0.0455  & 23.23  & 0.8176  & 0.1545  & 0.1183 \\
       & 0.0672  & 24.24  & 0.8578  & 0.1204  & 0.0954 \\
       & 0.0926  & 25.03  & 0.8858  & 0.0978  & 0.0785 \\
       & 0.1222  & 25.55  & 0.9018  & 0.0842  & 0.0675 \\
    \bottomrule
  \end{tabular}
\end{table*}

\begin{table*}[t]
  \centering
  \caption{Quantitative comparison on the DIV2K validation set.}
  \label{tab:div2k}
  \small
  \setlength{\tabcolsep}{5pt}
  \begin{tabular}{@{}l B P M L D@{}}
    \toprule
    \textbf{Method} &
    \multicolumn{1}{c}{\textbf{bpp}} &
    \multicolumn{1}{c}{\textbf{PSNR (dB)}$\,\uparrow$} &
    \multicolumn{1}{c}{\textbf{MS-SSIM}$\,\uparrow$} &
    \multicolumn{1}{c}{\textbf{LPIPS}$\,\downarrow$} &
    \multicolumn{1}{c}{\textbf{DISTS}$\,\downarrow$}  \\
    \midrule
    \multirow{4}{*}{DDCM}
       & 0.0133  & 18.17  & 0.6022  & 0.3697  & 0.2115 \\
       & 0.0305  & 20.00  & 0.7383  & 0.2357  & 0.1334 \\
       & 0.0648  & 20.73  & 0.7835  & 0.1930  & 0.1082 \\
       & 0.1143  & 21.65  & 0.8301  & 0.1535  & 0.0890 \\
    \midrule
    \multirow{5}{*}{DiffC}
       & 0.0076  & 16.85  & 0.5533  & 0.3860  & 0.1943 \\
       & 0.0195  & 19.26  & 0.7115  & 0.2558  & 0.1393 \\
       & 0.0526  & 22.01  & 0.8422  & 0.1506  & 0.0935 \\
       & 0.0864  & 23.35  & 0.8861  & 0.1131  & 0.0756 \\
       & 0.1147  & 24.04  & 0.9045  & 0.0971  & 0.0669 \\
    \midrule
    \multirow{6}{*}{Turbo-DDCM}
       & 0.0075  & 16.82  & 0.5290  & 0.4144  & 0.2197 \\
       & 0.0240  & 19.61  & 0.7173  & 0.2553  & 0.1439 \\
       & 0.0436  & 21.19  & 0.7979  & 0.1904  & 0.1118 \\
       & 0.0646  & 22.21  & 0.8422  & 0.1517  & 0.0937 \\
       & 0.0781  & 22.69  & 0.8599  & 0.1362  & 0.0856 \\
       & 0.1170  & 23.65  & 0.8911  & 0.1081  & 0.0706 \\
    \midrule
    \multirow{8}{*}{\textbf{Foresight-DDCM}}
       & 0.0240  & 20.44  & 0.7445  & 0.2783  & 0.1635 \\
       & 0.0356  & 21.52  & 0.7952  & 0.2176  & 0.1310 \\
       & 0.0436  & 22.04  & 0.8179  & 0.1933  & 0.1193 \\
       & 0.0646  & 23.04  & 0.8572  & 0.1495  & 0.0957 \\
       & 0.0781  & 23.52  & 0.8740  & 0.1318  & 0.0858 \\
       & 0.0928  & 23.89  & 0.8863  & 0.1189  & 0.0775 \\
       & 0.1086  & 24.24  & 0.8964  & 0.1083  & 0.0727 \\
       & 0.1170  & 24.40  & 0.9009  & 0.1046  & 0.0709 \\
    \midrule
    \multirow{5}{*}{DiffEIC}
       & 0.0234  & 16.30  & 0.5849  & 0.3603  & 0.1842 \\
       & 0.0443  & 18.43  & 0.7164  & 0.2482  & 0.1409 \\
       & 0.0681  & 20.52  & 0.8042  & 0.1779  & 0.1082 \\
       & 0.1001  & 22.13  & 0.8651  & 0.1299  & 0.0858 \\
       & 0.1321  & 22.18  & 0.8931  & 0.1092  & 0.0743 \\
    \midrule
    \multirow{4}{*}{MS-ILLM}
       & 0.0063  & 18.67  & 0.5677  & 0.4872  & 0.3426 \\
       & 0.0112  & 19.87  & 0.6653  & 0.3779  & 0.2873 \\
       & 0.0572  & 23.41  & 0.8691  & 0.1528  & 0.1584 \\
       & 0.0999  & 24.86  & 0.9123  & 0.1051  & 0.1303 \\
    \midrule
    \multirow{3}{*}{PerCo (SD)}
       & 0.0047  & 13.57  & 0.3369  & 0.5805  & 0.3043 \\
       & 0.0342  & 16.69  & 0.6209  & 0.3286  & 0.1866 \\
       & 0.1279  & 20.71  & 0.8421  & 0.1528  & 0.0945 \\
    \midrule
    \multirow{5}{*}{StableCodec}
       & 0.0076  & 18.06  & 0.5902  & 0.3188  & 0.1856 \\
       & 0.0134  & 19.10  & 0.6754  & 0.2569  & 0.1496 \\
       & 0.0205  & 19.89  & 0.7309  & 0.2171  & 0.1297 \\
       & 0.0289  & 20.51  & 0.7684  & 0.1929  & 0.1184 \\
       & 0.0380  & 20.92  & 0.7906  & 0.1771  & 0.1113 \\
    \midrule
    \multirow{4}{*}{DiT-IC}
       & 0.0098  & 16.98  & 0.5577  & 0.2649  & 0.1690 \\
       & 0.0506  & 20.81  & 0.8140  & 0.1243  & 0.0902 \\
       & 0.0860  & 22.18  & 0.8617  & 0.0990  & 0.0713 \\
       & 0.1050  & 22.49  & 0.8692  & 0.0948  & 0.0651 \\
    \midrule
    \multirow{5}{*}{RDEIC}
       & 0.0285  & 20.19  & 0.7480  & 0.2001  & 0.1588 \\
       & 0.0507  & 21.64  & 0.8201  & 0.1520  & 0.1265 \\
       & 0.0743  & 22.71  & 0.8663  & 0.1195  & 0.1004 \\
       & 0.1011  & 23.63  & 0.8944  & 0.0974  & 0.0820 \\
       & 0.1314  & 24.26  & 0.9100  & 0.0843  & 0.0720 \\
    \bottomrule
  \end{tabular}
\end{table*}

\begin{table*}[t]
  \centering
  \caption{Quantitative comparison on the CLIC 2020 Professional test set.}
  \label{tab:clic2020}
  \small
  \setlength{\tabcolsep}{5pt}
  \begin{tabular}{@{}l B P M L D@{}}
    \toprule
    \textbf{Method} &
    \multicolumn{1}{c}{\textbf{bpp}} &
    \multicolumn{1}{c}{\textbf{PSNR (dB)}$\,\uparrow$} &
    \multicolumn{1}{c}{\textbf{MS-SSIM}$\,\uparrow$} &
    \multicolumn{1}{c}{\textbf{LPIPS}$\,\downarrow$} &
    \multicolumn{1}{c}{\textbf{DISTS}$\,\downarrow$}  \\
    \midrule
    \multirow{4}{*}{DDCM}
       & 0.0133  & 20.73  & 0.7117  & 0.3062  & 0.1782 \\
       & 0.0305  & 22.83  & 0.8150  & 0.1851  & 0.1110 \\
       & 0.0648  & 23.62  & 0.8467  & 0.1496  & 0.0924 \\
       & 0.1143  & 24.54  & 0.8772  & 0.1187  & 0.0770 \\
    \midrule
    \multirow{5}{*}{DiffC}
       & 0.0072  & 18.90  & 0.6468  & 0.3515  & 0.1763 \\
       & 0.0181  & 21.69  & 0.7836  & 0.2159  & 0.1247 \\
       & 0.0483  & 24.74  & 0.8839  & 0.1194  & 0.0834 \\
       & 0.0789  & 26.17  & 0.9157  & 0.0881  & 0.0671 \\
       & 0.1061  & 26.92  & 0.9292  & 0.0747  & 0.0588 \\
    \midrule
    \multirow{6}{*}{Turbo-DDCM}
       & 0.0075  & 18.88  & 0.6361  & 0.3696  & 0.1917 \\
       & 0.0240  & 22.33  & 0.8001  & 0.2016  & 0.1185 \\
       & 0.0436  & 24.08  & 0.8591  & 0.1422  & 0.0909 \\
       & 0.0646  & 25.19  & 0.8895  & 0.1117  & 0.0755 \\
       & 0.0781  & 25.69  & 0.9017  & 0.0993  & 0.0691 \\
       & 0.1170  & 26.67  & 0.9225  & 0.0791  & 0.0577 \\
    \midrule
    \multirow{8}{*}{\textbf{Foresight-DDCM}}
       & 0.0240  & 23.32  & 0.8198  & 0.2178  & 0.1320 \\
       & 0.0356  & 24.55  & 0.8576  & 0.1655  & 0.1067 \\
       & 0.0436  & 25.16  & 0.8746  & 0.1428  & 0.0944 \\
       & 0.0646  & 26.22  & 0.9011  & 0.1086  & 0.0761 \\
       & 0.0781  & 26.70  & 0.9117  & 0.0960  & 0.0688 \\
       & 0.0928  & 27.09  & 0.9199  & 0.0862  & 0.0632 \\
       & 0.1086  & 27.42  & 0.9266  & 0.0791  & 0.0594 \\
       & 0.1170  & 27.58  & 0.9293  & 0.0763  & 0.0575 \\
    \midrule
    \multirow{5}{*}{DiffEIC}
       & 0.0199  & 17.82  & 0.6606  & 0.3520  & 0.1766 \\
       & 0.0372  & 20.15  & 0.7763  & 0.2285  & 0.1340 \\
       & 0.0593  & 22.50  & 0.8491  & 0.1515  & 0.1018 \\
       & 0.0890  & 24.31  & 0.8964  & 0.1069  & 0.0788 \\
       & 0.1203  & 23.88  & 0.9168  & 0.0898  & 0.0691 \\
    \midrule
    \multirow{5}{*}{MS-ILLM}
       & 0.0057  & 20.62  & 0.6599  & 0.4475  & 0.3039 \\
       & 0.0095  & 21.99  & 0.7337  & 0.3436  & 0.2513 \\
       & 0.0443  & 25.71  & 0.8890  & 0.1269  & 0.1328 \\
       & 0.0773  & 27.17  & 0.9237  & 0.0855  & 0.1086 \\
       & 0.1414  & 28.95  & 0.9521  & 0.0551  & 0.0826 \\
    \midrule
    \multirow{3}{*}{PerCo (SD)}
       & 0.0047  & 14.46  & 0.4123  & 0.5744  & 0.2860 \\
       & 0.0342  & 18.35  & 0.7057  & 0.2866  & 0.1645 \\
       & 0.1279  & 22.68  & 0.8777  & 0.1257  & 0.0843 \\
    \midrule
    \multirow{5}{*}{StableCodec}
       & 0.0074  & 20.15  & 0.6911  & 0.2784  & 0.1670 \\
       & 0.0126  & 21.37  & 0.7584  & 0.2175  & 0.1359 \\
       & 0.0191  & 22.28  & 0.8014  & 0.1788  & 0.1170 \\
       & 0.0271  & 23.06  & 0.8309  & 0.1544  & 0.1053 \\
       & 0.0362  & 23.53  & 0.8487  & 0.1394  & 0.0975 \\
    \midrule
    \multirow{4}{*}{DiT-IC}
       & 0.0098  & 19.35  & 0.6682  & 0.2218  & 0.1503 \\
       & 0.0449  & 23.58  & 0.8608  & 0.0995  & 0.0804 \\
       & 0.0813  & 25.19  & 0.9007  & 0.0751  & 0.0606 \\
       & 0.1017  & 25.56  & 0.9071  & 0.0704  & 0.0553 \\
    \midrule
    \multirow{5}{*}{RDEIC}
       & 0.0239  & 22.48  & 0.8064  & 0.1744  & 0.1433 \\
       & 0.0425  & 24.10  & 0.8612  & 0.1286  & 0.1140 \\
       & 0.0634  & 25.33  & 0.8967  & 0.0977  & 0.0899 \\
       & 0.0880  & 26.37  & 0.9188  & 0.0780  & 0.0727 \\
       & 0.1169  & 27.11  & 0.9317  & 0.0660  & 0.0630 \\
    \bottomrule
  \end{tabular}
\end{table*}

\end{document}